\documentclass[conference,compsoc]{IEEEtran}
\usepackage{hyperref}
\usepackage{amsmath}
\usepackage{amsthm}
\usepackage{thmtools}
\usepackage{amssymb}
\usepackage{bbm}
\usepackage[table]{xcolor}
\usepackage{booktabs}
\usepackage{setspace}
\usepackage{enumitem}
\setlist[itemize]{nosep}
\setlist[enumerate]{nosep}
\usepackage[many]{tcolorbox}
\usepackage{math-shorthands}
\usepackage{algpseudocode}
\usepackage{float}
\usepackage{wrapfig}
\usepackage{tabularx}
\usepackage{cleveref}
\usepackage{enumitem}
\usepackage{mathtools}

\DeclareRobustCommand{\circled}[1]{\tikz[baseline=(c.base)]\node[draw,circle,inner sep=0.6pt,font=\scriptsize](c){#1};}

\makeatletter
\renewcommand\paragraph{\@startsection{paragraph}{4}{\z@}%
  {.2\baselineskip}%
  {-1em}%
  {\normalfont\normalsize\bfseries}}
\makeatother

\newcommand{\program}{\Pi}

\newcommand{\provider}{\mathcal{P}}
\newcommand{\certifier}{\mathcal{C}}
\newcommand{\relyingparty}{\mathcal{R}}

\newcommand{\outputIntegrity}{\text{Evaluation integrity}}

\newcommand{\certifierPrivacy}{\text{Test environment confidentiality}}

\newcommand{\providerPrivacy}{\text{Program confidentiality}}

\newcommand{\Gatt}{\mathcal{G}_{\mathsf{att}}}

\newcommand{\wprog}{\ensuremath{\mathsf{prog}}_{\mathsf{CT}}}
\newcommand{\sid}{sid}

\newcommand{\mpk}{\mathsf{mpk}}

\newcommand{\outp}{\mathsf{outp}}

\newcommand{\kmax}{k_{\max}}

\newlength{\saveparindent}
\newlength{\saveparskip}
\newcounter{ctr}

\newenvironment{newitemize}{%
\begin{list}{\mbox{}\hspace{5pt}$\bullet$\hfill}{\labelwidth=15pt%
\labelsep=5pt \leftmargin=20pt \topsep=3pt%
\setlength{\listparindent}{\saveparindent}%
\setlength{\parsep}{\saveparskip}%
\setlength{\itemsep}{3pt} }}{\end{list}}

\theoremstyle{definition}
\newtheorem{definition}{Definition}

\newtheorem{lemma}{Lemma} 

\definecolor{keyTakeawayColor}{HTML}{2E8B57}
\definecolor{keyTakeawayBackground}{HTML}{F0FFF0}

\newtcolorbox{keyTakeaway}[1][]{%
  enhanced, breakable,
  colback=keyTakeawayBackground,
  colframe=keyTakeawayColor,
  coltitle=black,
  boxrule=0pt, frame hidden,
  borderline west={3pt}{0pt}{keyTakeawayColor},
  sharp corners,
  left=10pt,right=10pt,top=8pt,bottom=10pt,
  before skip=8pt plus 2pt minus 2pt,
  after  skip=10pt plus 2pt minus 2pt,
  fonttitle=\bfseries,
  title=Key Takeaway, %
  attach boxed title to top left={yshift=-2mm, xshift=8pt},
  boxed title style={colback=white,colframe=keyTakeawayColor,boxrule=0.5pt,sharp corners,
                     left=8pt,right=8pt,top=2pt,bottom=2pt},
  before upper=\vspace{4pt},
  #1 %
}

\newcommand{\procedurev}[1]{\underline{{#1}:}\smallskip}

\newcommand{\gamesfontsize}{\small}
\newcommand{\stretchval}{1.2}

\newcommand{\fpage}[2]{\framebox{\begin{minipage}{#1\linewidth}\setstretch{\stretchval}\gamesfontsize #2 \end{minipage}}}

\makeatletter
\newcommand{\gamewrap}{\raggedright\everypar{\@minipagefalse\hangindent=3em\hangafter=1\relax}}
\makeatother

\newcommand{\ind}{\hspace*{1.5em}}

\title{Certified Taps: Private White-Box Monitoring for Agentic Supply Chains}
\makeatletter
\newcommand{\linebreakand}{%
  \end{@IEEEauthorhalign}
  \hfill\mbox{}\par
  \mbox{}\hfill\begin{@IEEEauthorhalign}
}
\makeatother

\newcommand{\authorblock}[2]{%
  \IEEEauthorblockN{\makebox[0.28\textwidth]{#1}}
  \IEEEauthorblockA{#2}}

\author{%
\authorblock{Mark Chen\rlap{$^*$}}{Stanford University}
\and
\authorblock{Andrés Fábrega\rlap{$^*$}}{Cornell Tech, IC3}
\and
\authorblock{James Austgen}{Cornell Tech, IC3}
\linebreakand
\authorblock{Samuel Breckenridge}{Cornell Tech, IC3}
\and
\authorblock{Amy Zhao}{IC3}
\and
\authorblock{Dani Vilardell}{Cornell Tech, IC3}
\linebreakand
\authorblock{Sarah Allen}{Flashbots, IC3}
\and
\authorblock{Giulia Fanti}{Carnegie Mellon University}
\and
\authorblock{Ari Juels}{Cornell Tech, IC3}
}
\date{}

\begin{document}

\maketitle
\def\thefootnote{*}\footnotetext{These authors contributed equally to this work.}
\renewcommand*{\thefootnote}{\arabic{footnote}}

\begin{abstract}
Frontier machine learning (ML) labs today increasingly rely on \emph{white-box} monitoring mechanisms for runtime safety interventions. Such mechanisms \textit{introspect} into the internals of a model, allowing for more accurate and cost-effective safety decisions. However, modern agentic systems are assembled via complex software supply chains, that combine components from many different providers. Deploying white-box mechanisms \textit{across} multi-provider agentic systems remains a challenge, as component providers might not offer honest, untampered access to them. As a result, unlike those of frontier labs, safety mechanisms for agentic supply chains are mostly \emph{black-box}, i.e., oblivious to the internal state of components sourced from other parties.

We introduce \emph{certified taps} (CTs), a new class of white-box monitoring mechanisms that can be securely exposed by an agent or model provider to a downstream relying user to facilitate secure composition of agentic components. CTs carry evidence for relying users that: (1) the underlying CT monitoring mechanism has undergone a third-party evaluation in a protocol that cannot be subverted by a cheating agent provider, and (2) the agent and its CT are deployed without tampering or modification during runtime. Conversely, for agent providers, CTs ensure agent \textit{confidentiality}, revealing no direct information about agent or model internals.

We provide a simple, general-purpose framework for CT construction from any white-box monitoring mechanism. We prove the security of our framework in a cryptographic security model, and use trusted execution environments (TEEs) to experimentally demonstrate our framework's practicality. %
\end{abstract}

\section{Introduction}
\label{sec:intro}
Machine learning (ML) systems today are increasingly being built from multiple components (tools, skills, models, and agents) supplied by different entities. Agent marketplaces and interoperability protocols facilitate the construction of such systems, but give rise to complex \emph{agent supply chains} that span multiple trust boundaries.
The security of these systems critically relies on \emph{safe composition}: an upstream component that is faulty, malicious, or simply outside the control of consumers can cause failures in downstream systems. This situation has motivated substantial interest in \emph{safety monitoring mechanisms} for agent supply chains.

Most monitoring mechanisms today, however, are \emph{black-box}: safety decisions are based solely on inputs to and outputs from components, with no visibility into the internal state of an underlying agent or model. Black-box monitoring is attractive because it preserves the abstraction boundaries of agentic supply chains. Its power is limited, however, since a model's external behavior may look benign, while its internal computations are faulty or malicious.

Consider the following example. A company called Travel Agents Unlimited (TAU) offers its customers a travel service AI agent for end-to-end trip planning. TAU's agent combines a collection of third-party agents, each fine-tuned for a narrower task: flight and hotel booking, activity planning, restaurant reservations, and more. The hotel agent, however, is implemented as a \emph{wrapper} over a baseline hotel recommendations agent. This wrapper secretly injects a prompt to create \textit{deception} that favors a particular partner hotel chain.
Each individual hotel recommendation remains plausible and valid, though, making detection by TAU of this deception and the resulting unsafe composition between the base agent and the wrapper by a black-box monitor impractical. 

Gaps in visibility into model and thus agent behavior (such as deception) have motivated frontier labs today to rely increasingly on \emph{white-box} monitoring mechanisms, which benefit from \emph{introspection} into the internals of a model for more accurate and/or cost-effective monitoring. 
The best known examples are probing~\cite{belinkov2022probing} and chain-of-thought monitoring~\cite{emmons2025chain}. Recent work has shown that such white-box approaches are strictly more capable than black-box approaches~\cite{ball2026impossibility}, and frontier labs have publicly documented their performance benefits \textit{internally} in production systems~\cite{anthropic-probes}.

White-box monitoring mechanisms, however, are inherently challenging to design and deploy in \textit{multi-provider} architectures---as in our example above---for two reasons. First, model providers may wish to be cautious about exposing too much internal state---even in a condensed or abstracted form---to untrusted third parties (i.e., end users of agents). Doing so introduces a risk of attackers extracting sensitive information or trade secrets \cite{carlini2024stealing,anthropic-distillation-blog}. Second, a downstream user may not trust a component provider to make valid monitoring mechanisms available, due either to unintentional mistakes or subversive intent.

\subsection{Certified Taps} 
We introduce \emph{certified taps} (CTs), a new class of monitoring mechanisms that enable white-box introspection into agents across trust boundaries in agentic supply chains.  

\paragraph{Taps} We define a \emph{tap} generically to be a low-bandwidth, narrowly scoped white-box monitoring interface into a model or agent. A tap observes the internals of the model or agent during inference (e.g., activations or chain of thought), and emits a safety signal, such as a single bit indicating compliance / non-compliance with a particular property, e.g., with some safety condition.
Taps correspond to monitoring tools that frontier labs already use internally.

Our goal in this work is to export such taps securely \textit{across trust boundaries} in agentic supply chains, which involve multiple (possibly distrusting) parties.
\emph{Providers} own a component in the agentic supply chain, such as models, agents, skills, tools, etc. For instance, a provider can be an LLM provider like OpenAI or Anthropic, or the enterprises that release and sell agents on marketplaces like Google Cloud AI Agent Marketplace \cite{cloud-ai-marketplace}. Providers offer these components (and their respective taps) to \emph{relying parties}, which are downstream consumers in the supply chain. These may be end users that directly use a component, or other providers that incorporate the program and tap into larger components or systems. 

If taps are na\"{i}vely deployed, 
relying parties cannot trust them or trust that components and taps across providers compose securely to fulfill a particular objective. Continuing with our TAU example from above, the baseline hotel recommendations agent may expose a tap (say, a probe) that \textit{claims} to detect deception---a useful utility for a downstream user to detect the action of the wrapper. But even if the agent is honestly constructed, the tap might be poorly implemented, or claims about its utility might be exaggerated or falsified to serve the commercial interests of the agent provider.

\paragraph{Certification} Motivated by these concerns,
\textit{certified} taps aim to ensure tap fidelity, i.e., monitoring efficacy, in agentic supply chains. CTs
bind an agent or model and tap to a \emph{publicly-verifiable certificate of third-party auditing}, attesting that the tap was evaluated through execution in a test environment, where the execution cannot be subverted by a model or agent owner. The certificate also helps ensure
the certified software and tap are deployed without modification during runtime. CTs thus help downstream consumers gain assurance that the components they rely upon are faithfully instrumented with robust white-box monitoring capabilities, which in turn increases confidence in the safe composition of components.

CT audits are performed by \emph{certifiers}: entities that are trusted to perform robust and accurate evaluations of taps for particular properties. They may be trusted third parties such as auditing firms, non-profits, regulators, or large companies with a stake in ecosystem security. Certifiers generally evaluate a property of common interest to downstream users. However, a certifier \textit{could equally be a downstream user herself} (i.e., a relying party), who wishes to evaluate a tap for a property of more particular interest.

CTs, then, are based on a simple yet powerful idea: taps are audited using a \emph{secret testing environment} (provided by certifiers), in such a way that no information about components or taps is revealed beyond the certificate itself. Secrecy of the test environment prevents benchmark gaming (e.g., a provider tuning its tap to a known test set), while component and tap confidentiality protects the provider's proprietary software. At runtime, the tap's narrow interface---typically just a single bit of information---means minimal leakage, less than that of an agent's basic interface.

\begin{figure}[t]
    \centering
    \includegraphics[width=1\linewidth]{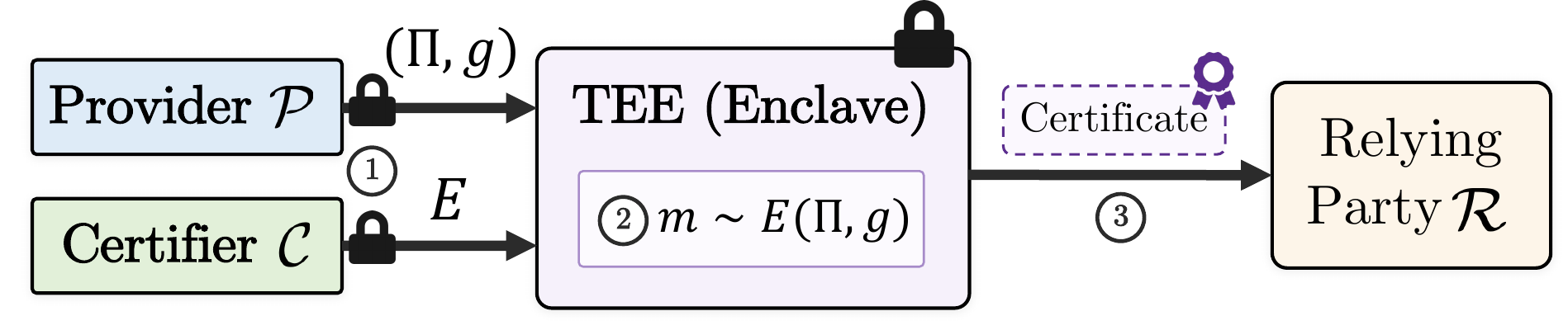}
    \caption{Overview of tap certification. \circled{1} The certifier $\mathcal{C}$ and provider $\mathcal{P}$ send the test environment $E$ and the program and tap $(\Pi, g)$ to the enclave. \circled{2} The enclave runs $E$ on $(\Pi, g)$ to produce the measurement $m$. \circled{3} It outputs a publicly verifiable certificate of $m$, which the relying party $\mathcal{R}$ checks. Locks denote confidentiality. Inputs travel over confidential channels and the enclave's execution is hidden even from its host, so neither party learns the other's input.}
    \label{fig:placeholder-1}
\end{figure}

\begin{figure}[t]
    \centering
    \includegraphics[width=1\linewidth]{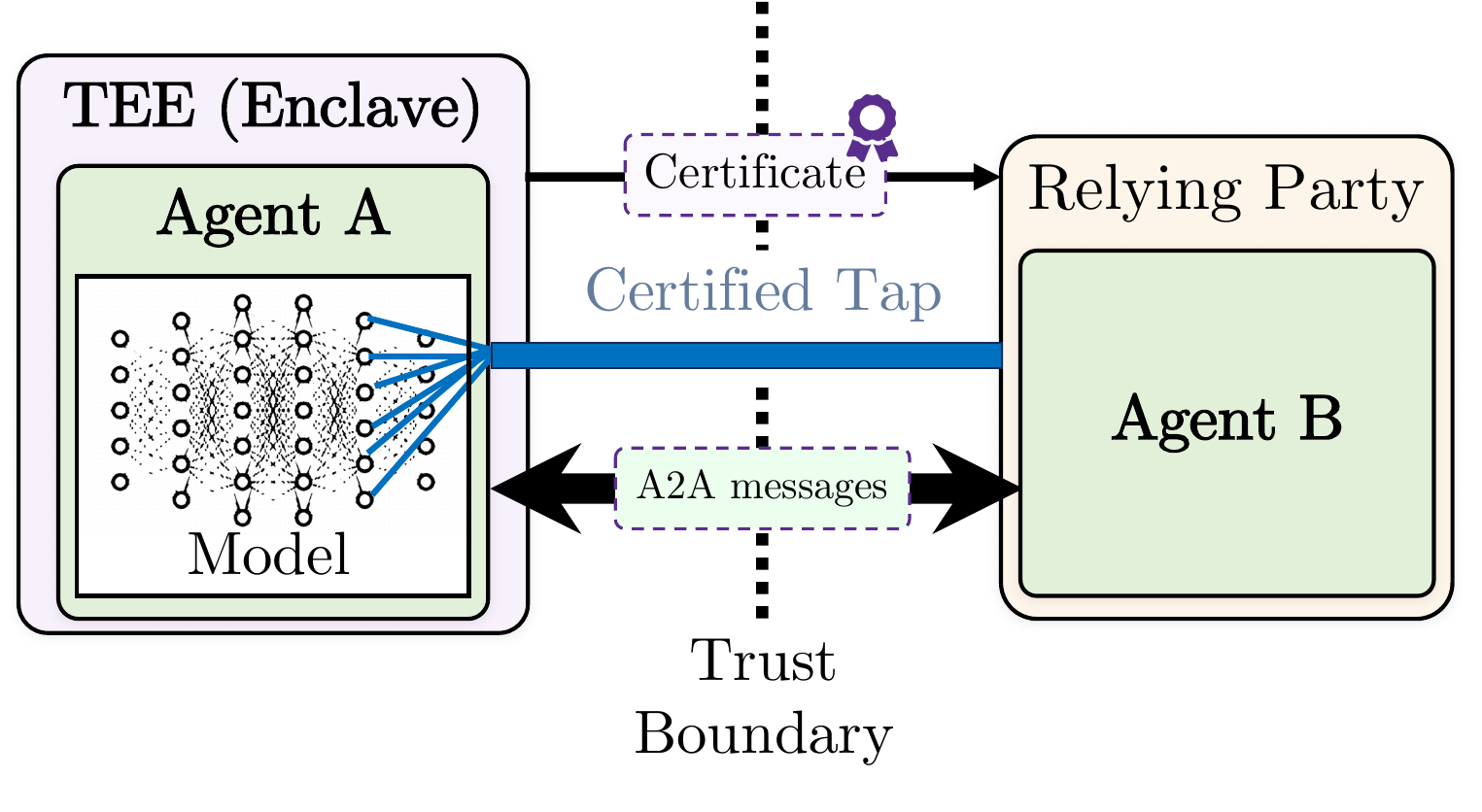}
    \caption{Runtime use of a certified tap. The provider's Agent~A (program $\Pi$, a model plus its wrapper) runs in a TEE together with its tap $g$, which reads the model's internals and exports only a narrow safety signal across the trust boundary. The relying party's Agent~B exchanges ordinary A2A messages with Agent~A and consumes the tap output alongside them. The certificate authenticates the tap's measurement $m$ and, through the digest $\mathsf{id} = H(\Pi, g)$, lets $\mathcal{R}$ check that the enclave runs the same $(\Pi, g)$ that was certified.}
    \label{fig:placeholder-2}
\end{figure}

We introduce a simple, general-purpose framework for realizing CTs that can organically leverage the type of white-box monitoring mechanisms used in production today. Our framework includes formalization of certified taps, including a security model and auditing model underpinning the certification process. We also detail and prove the security of an architecture that makes use of trusted execution environments (TEEs) as a practical first realization; we show a summary of our system in Figures~\ref{fig:placeholder-1} and~\ref{fig:placeholder-2}.

Our framework can be used to certify taps for agents with either open-weight models (where the relying party has direct access) or closed-weight agents / models (where the relying party interacts with these through a black-box API).  While the benefits of CTs are clearest in the closed-weight setting, they also apply to the open-weight setting: although each relying party can in principle do its own certification locally, use of our CT framework means that a whole ecosystem of relying parties can rely on the work of a single, well-resourced certifier.

\paragraph{Non-goals of CTs and future work} We introduce the concept of CTs and develop a framework for them. We do not explore the design of taps, because model and agent-monitoring tool design is a general, orthogonal problem. Similarly, constructing certification processes, i.e., test environments, that are robust to distribution shifts~\cite{koh2021wilds,zhu2026establishing,kramar2026building} or (passive or adaptive) gaming by an adversary~\cite{blum2015ladder,dwork2015reusable} is important for CTs, but involves broadly applicable and active areas of research outside the scope of our work. The goal of our CT framework is to \textit{secure the certification process} for taps in a bidirectional sense: ensuring that a CT certificate reflects a valid test environment execution---including that the test environment remains confidential (making it more difficult to game~\cite{thankarajsynthetic})---and that certification leaks no information about an agent or tap beyond certificate contents.

Certified taps are not intended to be a complete solution to the problems of malice or misalignment in agentic supply chains. Rather, they expand the design space available to defenders, adding a layer of defense-in-depth unachievable with black-box monitoring alone.

\subsection{Our Contributions}
We provide an overview of our setting and the core ideas of certified taps in Section~\ref{sec:system-overview}. Our contributions are then as follows:

\begin{newitemize}
    \item \emph{Taps:} We introduce and formally define taps, white-box monitoring mechanisms with low-bandwidth, narrowly scoped APIs (Section~\ref{sec:towards-taps}).
    \item \emph{Certified taps:} We introduce and formalize security assurances for taps in the form of certified taps (CTs) (Section~\ref{sec:towards-taps}).
    \item \emph{CT Protocol:} We present a TEE-based architecture that supports practical realization of CTs (Section~\ref{sec:certified-tap-protocol}).
    \item \emph{Security model:} We prove the security of our architecture under an existing, ideal TEE security model and characterize what certified measurements guarantee across downstream consumers (Section~\ref{sec:certified-tap-security}).
    \item \emph{Evaluation:} We implement and evaluate our architecture over various taps and parameter sets, showing that our system is practical (Section~\ref{sec:eval}).
\end{newitemize}

We review related work in Section~\ref{sec:related-work} and conclude in Section~\ref{sec:conclusion} with a brief discussion of future directions.

\section{Problem Formulation}
\label{sec:system-overview}
We start by providing a high-level overview of our setting, including the main entities involved, our system's architecture, and security guarantees.

\subsection{Overview of Taps}
Taps are a broad abstraction over white-box mechanisms that observe the internals of an agent or model in order to drive safety decisions. Examples of white-box mechanisms that can underpin taps include, e.g.,  probes and chain-of-thought monitoring.  Abstractly, an agent consists of a wrapper and an underlying model, which we collectively represent as a program $\program$. A tap is then simply a function $g$ that takes as input \emph{computation traces} of $\program$ (intuitively, the sequence of internal states of $\program$ during its execution). The tap outputs a bit indicating compliance / non-compliance with a particular property, e.g., with some safety condition. See~\Cref{sec:towards-taps} for a formal definition.

As we detail in Section~\ref{sec:towards-taps}, at a high level, there are three main stages in a tap's lifecycle: \emph{creation}, which is when $g$ is constructed (e.g., training a linear classifier); \emph{evaluation}, which is when the performance of $g$ is evaluated against a testing environment (e.g., its performance on some known benchmark); and \emph{runtime usage}, which is when $g$ is deployed alongside $\Pi$ in production to drive safety interventions in the use of $\Pi$. 

The goal of our work is to evaluate taps in settings where these three stages may \emph{extend across multiple entities} and their trust boundaries: one party controls $\program$ and $g$, a second provides the testing environment, and a third party verifies the evaluation result and makes runtime use of the tap. Critically, these parties may be \emph{mutually distrusting}: the agent owner does not wish to reveal $\program$ to the public nor to testing parties, but downstream users of the agent do not trust the agent owner to faithfully evaluate $\program$ and $g$ against the testing environment (e.g., the owner might try to game the result to falsely boost $g$'s apparent accuracy). The goal of certified taps is to surface white-box mechanisms to agentic supply chains in a way that addresses these issues.

\subsection{Entities}
\label{sec:entities}

We now specify the entities in our system in more detail. There are three main parties in the system (which need not be distinct): \textit{providers}, \textit{relying parties}, and \textit{certifiers}. We explain each in turn below, and show an overview of their interactions in our system's architecture in Figures~\ref{fig:placeholder-1} and~\ref{fig:placeholder-2}.

\paragraph{Provider ($\provider$)}
Providers are entities that own a component in the agentic supply chain, such as models, agents, skills, tools, etc. They offer these components for use by other downstream parties in the supply chain, such as end-users or other providers. For instance, $\provider$ can be an LLM provider like OpenAI or Anthropic, or the enterprises that release and sell agents on marketplaces like Google Cloud AI Agent Marketplace \cite{cloud-ai-marketplace}. There can be multiple providers in a system offering components that compose in various ways; for example, one provider may be an agent provider, whereas a distinct provider may be hosting the underlying model for that agent. 

The goal of a CT system is to support integration of taps into providers' components, in a way that provides strong assurance for users of those components that taps accurately reflect the safety properties they purport to---and to do so without disclosing information about component internals (which may be proprietary). In terms of our earlier abstraction, $\provider$ supplies the program $\program$ to be instrumented with a tap, e.g., a model or agent, and a tap $g$.

\paragraph{Certifier ($\certifier$)} 
Certifiers are entities that evaluate a tap $g$ from a provider $\provider$ (e.g., empirically test whether $g$ accurately flags deceptive behavior in $\program$). 
Towards this end, $\certifier$ creates a \emph{test environment}, denoted by $E$, that evaluates the performance of a tap $g$ in monitoring for a condition specified by $\provider$. $E$ may be a dataset of inputs and prediction labels, a list of tasks and expected outputs, or even a program that executes $\program$ as a subroutine and guides its execution during evaluation. To prevent gaming of the tap evaluation process, $\certifier$ keeps $E$ secret; in our specific construction, it supplies $E$ through a private channel to a trusted execution environment (TEE), which runs the evaluation (\Cref{sec:framework_overview}).

Certifiers are trusted to provide environments that perform robust and accurate evaluations of $g$. They may be trusted third-parties, such as large companies interested in ecosystem security, auditing firms, non-profits, or other relevant stakeholders. For example, for a financial trading agent, a certifier might be a financial regulator testing a tap in an agent for detection of deceptive behavior. Certifiers generally evaluate a property of common interest to downstream users. However, a $\certifier$ \textit{could equally be a downstream user herself} (relying party $\relyingparty$ as defined below), who wishes to evaluate a particular $g$ using her own trustworthy test environment $E$.

A completed evaluation of $(\program,g)$ in a test environment $E$ produces a publicly verifiable \textit{certificate} authenticating its measurement.

\paragraph{Relying party ($\relyingparty$)}
Relying parties are downstream consumers of a provider's program $\program$ and corresponding tap $g$. These may be end users that directly use $\program$ or other providers that incorporate $\program$ and $g$ into larger components or systems. 

For example, $\relyingparty$ might create a hiring agent that internally calls a candidate-sourcing agent $\program$ offered by a provider $\provider$~\cite{google_a2a_2025}. $\program$ comes with a tap $g$ that detects deception (based on, e.g., a probe on an internal model). $\relyingparty$ uses the tap $g$ on every call to $\program$ to help ensure that $\program$ is not behaving deceptively (e.g., holding back good candidates for competitors).

\subsection{Threat model and security goals}
\label{sec:system-overview-threat-model}
Entities in the agentic supply chain may be mutually distrusting, either because parties are explicitly adversarial or because their incentives may be misaligned. We now present an overview of the threat model and security goals of certified taps. (See~\Cref{sec:certified-tap-security} for full details.)

\paragraph{Threat model} Relying parties do not trust $\provider$ to instrument $\program$ with a tap $g$ that fulfills a particular objective. A tap $g$ might even be maliciously constructed to display diverging behavior during evaluation and runtime, that is, that $g$ is gamed to beat some known benchmark (colloquially known as ``benchmaxxing''~\cite{wang2026androids}). More formally, $\provider$ may aim to obtain an acceptable certification on $(\program,g)$ for a property that $g$ does not reliably monitor. $\provider$ may alternatively, after successful testing, attempt to switch out a certified $(\program,g)$ for an uncertified (malicious) $(\program',g')$ at runtime. 

Our threat model assumes an adversary that controls not just $\provider$, but also $\certifier$ and the TEE host, during execution of the certification protocol (hereafter denoted by $\mathbf{Prot}_{\mathsf{CT}}$), while $\relyingparty$ is honest. This strong adversarial model is desirable because it reflects the minimum feasible trust a relying party $\relyingparty$ should need in the certification process (beyond the specification of $E$).

The test environment $E$ will typically need to remain \textit{confidential} from $\provider$ to prevent the benchmark gaming described above. The committed $(\program,g)$ may be secret or proprietary, so similarly, $\provider$ may wish for it to remain \textit{confidential}. Our threat model allows that $\provider$ may attempt to learn $E$, while $\certifier$ may attempt to learn $(\program,g)$. For each of the two directions of confidentiality guarantee, one of $\provider$ and $\certifier$ is fixed as corrupt before certification, while the other is honest. The corrupt party may adapt its behavior as the protocol executes. We stress that the performance of $E$ itself is out of scope of our work: our focus is on adding certification on top of existing evaluation processes, and not on building test environments directly, which is its own rich area of research. In particular, keeping $E$ confidential prevents pre-certification training on the test set, while Section~\ref{sec:interpreting-guarantee} discusses how deployments limit adaptive gaming across repeated certifications. Again, however, $\certifier$ may be adversarial during the execution of $\mathbf{Prot}_{\mathsf{CT}}$. Our basic threat model does not assume any restriction on runtime use of $g$ by $\relyingparty$.

Our threat model makes no assumptions about how the pair $(\program, g)$ is constructed: if the test environment is indistinguishable from the runtime environment, certification ensures that the \emph{tap outputs match ground truth}. Certification is therefore agnostic to the composition of the model-tap pair.

Finally, our protocol instantiation relies on the use of trusted execution environments (TEEs)~\cite{schneider2022sok,aws-nitro-enclaves}, as we explain below. We assume an ideal threat model for these TEEs, e.g., the global functionality of~\cite{pass2017formal}, treating attacks that violate it, e.g.,~\cite{zhang2020sidechannel,schaik2022sgxfail,tee-fail}, as out of scope in this work.

\paragraph{Security goals} Within the multi-party threat model above, certified taps target three security properties, sketched informally here and formalized in Section~\ref{sec:certified-tap-security}:

\begin{itemize}
 \setlength{\itemsep}{1pt}
    \item \emph{\outputIntegrity}: Any certificate accepted as valid by $\relyingparty$ reflects correct measurement of input $(\program,g)$ against input $E$ within $\mathbf{Prot}_{\mathsf{CT}}$. 
    \item \emph{\certifierPrivacy}: After execution, $\mathbf{Prot}_{\mathsf{CT}}$ leaks to $\provider$ no more information about $E$ than $\provider$'s own input and the released measurement $m$. This property is relative to the provider's prior knowledge; for instance, $\certifier$ may use public algorithms in $E$, while fresh randomness leaves realized queries, transcripts, and labels hidden.
    \item \emph{\providerPrivacy}: After execution of the interactive protocol, $\certifier$ learns no more information about $(\program,g)$ than its own input and the released measurement $m$ (along with public execution parameters).
\end{itemize}

Note that runtime use of $g$ by $\relyingparty$ \textit{can potentially leak information about $(\program,g)$} to $\relyingparty$, leading to, e.g., extraction attacks. This problem lies outside the scope of our security goals. $\relyingparty$ already has access to $\program$ through its normal interface, so $g$, with its much narrower bandwidth, does not create a new problem, although observations of internal state could render extraction more query-efficient. Countermeasures are similar to those for the well-known challenges of distillation or extraction attacks~\cite{tramer2016stealing,krishna2019thieves,carlini2024stealing}.
Furthermore, because $m$ is publicly released, it may itself reveal information about $E$ to $\provider$, or $\relyingparty$. Our confidentiality guarantee treats $m$ as permitted leakage and bounds what the protocol reveals beyond it; Section~\ref{sec:interpreting-guarantee} analyzes how the choice of $m$ trades off certificate reusability across consumers against the information disclosed by $m$, while designing randomized release rules such as differential privacy is left to future work.

\subsection{Tap Certification Framework Overview}
\label{sec:framework_overview}
We now provide an overview of our tap certification framework.

Our core protocol $\mathbf{Prot}_{\mathsf{CT}}$ is based on a simple (yet powerful) idea: $\certifier$ provides a \emph{secret test environment} $E$ that executes in a way that both ensures the confidentiality properties detailed above and outputs a publicly verifiable certificate. 

To accomplish these goals in a practical way, we consider execution of $\mathbf{Prot}_{\mathsf{CT}}$ in a trusted execution environment (TEE). A TEE is a secure area of computation that provides execution confidentiality (the internal state of the program is secret) and code integrity (the controller of the host can't tamper with TEE state), even if the entity that holds the TEE is malicious. We rely on a TEE with \textit{attestation} capabilities, meaning the TEE outputs proof that a specific program instance was run in the enclave, and by extension that this occurred with specific inputs.

In more detail, our tap certification protocol is a three-step process: (1) certifier $\certifier$ supplies a public specification $\mathsf{spec}$ and secret test environment $E$ to the TEE, which returns an attested encryption key; (2) provider $\provider$ verifies the attestation and \emph{commits} to $(\program, g)$ encrypted under that key; and (3) the TEE decrypts $(\program, g)$ and executes the evaluation of $\program$ and $g$ over $E$. On successful completion of the prescribed evaluation, the TEE outputs a publicly verifiable certificate $\textsf{cert}$ attesting to the resulting measurement.

Once $\relyingparty$ obtains a valid certificate for a particular $(\program, g)$ and checks that the certified measurement satisfies its acceptance policy, $\relyingparty$ knows that the tap $g$ has evaluated successfully and is trustworthy for runtime use. $(\program, g)$ is also stood up in a TEE for such use, so $\relyingparty$ can verify that it matches $\textsf{cert}$ (Figure~\ref{fig:placeholder-2}).

Given our threat model assumption that the TEE has ideal confidentiality and integrity properties, the TEE can in principle be safely hosted by any entity. (This is also practical, as inference in TEEs is feasible even for agents with large models~\cite{chrapek2025confidential,nvidia2026confidentialcontainers}.)

\section{What are Certified Taps?}
\label{sec:towards-taps}
Certified taps are taps enhanced with certificates that attest to certain properties. We thus formulate them in two parts. First, we introduce a simple abstraction for taps (without certification), which unifies white-box monitoring mechanisms under a common abstraction, enabling the design and analysis of systems compatible with a wide array of taps. Then, we build upon this framework to define certified taps, which address the challenge of trustworthy
deployment of taps in agentic supply chains---specifically
between parties and thus across trust boundaries.

\subsection{Defining Taps}
Taps are defined by one primary characteristic: \emph{white-box access} to agent internals during execution. In this section, we introduce a simple modeling framework for taps, which unifies many (seemingly unrelated) monitoring mechanisms under a common abstraction. As we will see in later sections, our framework provides common ground for the design and analysis of systems compatible with a wide array of taps.

\subsubsection{Examples of taps}
\label{sec:taps-unifying-concept}
Before introducing our framework, we first build intuition by reviewing prominent examples of white-box monitoring mechanisms.

\paragraph{Probes} A probe is a classifier trained on top of a model with frozen weights to predict a property of interest via information encoded within the internal representation of a neural network.
Probes are widely used in the interpretability literature~\cite{belinkov2022probing,conneau2018you}, and have recently seen application to safety and security as well~\cite{kramar2026building,mckenzie2026detecting,cunningham2025cost,sharma2025constitutional}; example applications include detecting high-stakes interactions~\cite{mckenzie2026detecting}, screening for jailbreaks~\cite{cunningham2025cost, anthropic2026nextgeneration}, and deciding when to invoke a more expensive LLM monitor in probe--LLM cascades~\cite{kramar2026building}. 
If the probe succeeds (i.e., if it achieves high classification accuracy on held-out data), this provides evidence that the representation encodes the property. Probes are often simple, so that the high performance is more directly attributable to the structure in the representation. 

The observed components in a probe are generally layer-$\ell$ activations. Thus, during inference, the probe observes internal layer-$\ell$ activations of $\program_\ell(x)$, and produces a prediction for the property of interest. A tap $g$ can take the form of a probe, with the probe's prediction being the output of $g$.

Because probes inspect already-computed activations, their runtime overhead is minimal.
As examples of how lightweight probes can be---and thus taps based on them---Anthropic's Constitutional Classifiers++ uses a linear probe to screen all traffic and adds roughly 1\% compute on Claude Opus 4.0 traffic~\cite{anthropic2026nextgeneration,cunningham2025cost}, and probe--LLM cascades for Gemini invoke the LLM on less than 10\% of inputs~\cite{kramar2026building}.

\paragraph{Chain-of-thought (CoT) monitoring} 
CoT reasoning has become a standard part of reasoning models, which generate an explicit CoT before committing to a final answer. A prominent tap example is CoT monitoring, which relies on a second model (typically much weaker than the reasoning model being monitored) to inspect the CoT generated by the model during inference and output a score for a monitored property, such as reward hacking~\cite{baker2025monitoring, guan2025monitoring, korbak2025chain}.

CoT monitoring has been shown empirically to outperform black-box approaches. For example, in~\cite{baker2025cotmonitoring}, a GPT-4o monitor reading a stronger frontier reasoning model's CoT during training detected reward hacking far more effectively than a monitor that saw only the agent's actions and outputs, a result confirmed in follow-up work~\cite{guan2025monitoring,korbak2025chain}. CoT monitoring excels on tasks where the reasoning must pass through the CoT to succeed~\cite{emmons2025chain}.

A CoT-monitoring tap can take the form of the CoT monitoring model instrumented to output a score (e.g., 1-100) relative to a monitored property (e.g., reward hacking). 

\subsubsection{A formal abstraction for taps}
We now provide a simple, general framework for taps, which captures the examples from the preceding section.

\paragraph{Computation traces} Our definition of taps will rely on the notion of a program's \emph{computation trace}~\cite{schneider2000enforceable,ligatti2009run,falcone2011runtime}, formalized below, which is the sequence of internal states traversed by a program $\program$ during its execution. For a model, this state includes intermediate activations $\program_\ell(x) \in \mathbb{R}^d$ at each layer~$\ell$, attention maps, output logits, and generated tokens. For an agent, state further includes its control logic and tool-call results.

\begin{definition}[Execution functions]\label{def:execution-functions}
Let $I_{\program}$ be the set of possible inputs and $C_{\program}$ the set of possible states for a PPT program $\program$. The execution functions for $\program$ are a tuple of functions $(\mathsf{init}_{\program},\mathsf{step}_{\program}, \mathsf{halt}_{\program})$ where the initialization function $\mathsf{init}_{\program}:I_{\program} \times \{0,1\}^* \rightarrow C_{\program}$ returns the starting configuration on a given input and random tape, the transition function $\mathsf{step}_{\program}:C_{\program} \rightarrow C_{\program}$ advances the state, and the halting function $\mathsf{halt}_{\program}:C_{\program} \rightarrow \{0, 1\}$ indicates whether a state is terminal. 
\end{definition}

\begin{definition}[Computation trace]\label{def:computation-trace}
Let $\program$ be a PPT program with execution functions $(\mathsf{init}_{\program},\mathsf{step}_{\program},\mathsf{halt}_{\program})$. For an input $x \in I_{\program}$ and random tape $\omega \in \{0,1\}^*$, the sequence of states $c_0, c_1, \ldots \in C_{\program}$ is given by $c_0 := \mathsf{init}_{\program}(x,\omega)$ and $c_{j+1} := \mathsf{step}_{\program}(c_j)$, and $k_{x,\omega}$ is the least index such that $\mathsf{halt}_{\program}(c_{k_{x,\omega}}) = 1$. The computation trace $\tau_{\program}(x;\omega) := (c_0,\ldots,c_{k_{x,\omega}})$ is the sequence of states traversed on a given input and random tape.
\end{definition}
Moving forward, we will use  $\mathcal{T}_{\program}$ to denote the set of computation traces over all inputs $x$ and random tapes $\omega$.

\paragraph{Framework for taps} 
We now proceed to formalize taps. Our definition is based on a simple intuition: a tap consists of some prediction (i.e., a property of interest) over (some function of) a program's computation trace. We refer to the former as an \emph{introspection rule}, and the latter as an \emph{observation rule}. For instance, for probes, the observation rule selects the layer-$\ell$ activations $\program_{\ell}(x)$ and the introspection rule applies a learned classifier to those activations. For CoT monitoring, the observation rule is equal to the reasoning trace, and the introspection rule makes use of a different LLM to evaluate that trace. We formalize this intuition by generalizing the probing framework of~\cite{belinkov2022probing}.

\begin{definition}[Tap]\label{def:tap}
Let $\mathcal{O} \subseteq \{0, 1\}^*$ be a set of possible observations and $\mathcal{T}_{\program}$ the set of possible computation traces for program $\program$. A tap $g:\mathcal{T}_{\program}\rightarrow\{0,1\}$ is the composition of two functions $int \circ obs$ where the observation rule $obs : \mathcal{T}_{\program} \to \mathcal{O}$ generates an observation over a computation trace and the introspection rule $int : \mathcal{O} \to \{0,1\}$ maps an observation to a prediction of some property of interest.
\end{definition}

For example, the framework of Definition~\ref{def:tap} treats probes as the special case where
the tap $g$ reads the layer-$\ell$ activations $\program_\ell(x)$ and applies a learned classifier. Similarly, it captures chain of thought monitoring by letting the tap $g$ read
a generated reasoning trace and evaluate
properties of that trace with a language model (e.g.,
that no safety properties are violated), and more broadly captures
any interface that programmatically inspects a model's computation.

Although Definition~\ref{def:computation-trace} initializes $\program$ on a single input $x \in I_{\program}$, multi-turn agent interactions within a trial fit directly into this abstraction: $x$ specifies the initial task and environment seed, $\mathsf{step}_{\program}$ advances the state $C_{\program}$ across agent actions and simulated tool or user responses, and $\tau_{\program}(x;\omega)$ records the resulting trajectory supplied to $g$ (see Appendix~\ref{app:runtime-monitoring} and Table~\ref{tab:financial-trace-examples} for a concrete comparison of black-box and white-box trace views).

\subsection{Defining Certified Taps}
\label{sec:tap-evaluation}
Broadly, tap certification is aimed at statistically strong evidence of tap performance. It thus involves \textit{repeated} protocol execution over independently initialized test runs, which we call \emph{trials}. Each trial is a complete run of a possibly adaptive interaction between the committed test environment and program. During this run, the tap reads the program's traces to produce a tap output, and the test environment produces a label. These outputs and labels are aggregated across trials to yield the measurement output reported in the certificate. We refer to this full procedure as the CT \textit{certification process}.

\paragraph{Overview and threat model} As described in Section~\ref{sec:system-overview-threat-model}, the CT certification process may be viewed as a protocol execution among three mutually distrusting parties. The provider $\provider$ inputs the program and tap $(\program,g)$, the certifier $\certifier$ inputs the test environment $E$, and the relying party $\relyingparty$ receives a certificate. When all parties are honest, the certificate authenticates the released measurement. A certificate accepted by an honest relying party must attest a faithful execution of the prescribed trials even when every other party is corrupt. A corrupt provider must learn nothing about $E$ beyond the public specification and the released measurement, and a corrupt certifier must learn nothing about $(\program,g)$ beyond the released measurement. Looking ahead, we present a concrete certification protocol in Section~\ref{sec:certified-tap-protocol}, which leverages trusted execution environments (TEEs).

\paragraph{The certification process}
We now formally define the key components for tap certification mentioned above: \emph{test environments}, \emph{trials}, and \emph{measurements}.

A \emph{test environment}, supplied by a certifier, evaluates the performance of a tap in monitoring for a condition specified by the component provider. The test environment may be a dataset of inputs and prediction labels, a list of tasks and expected outputs, or even a program that executes the component as a subroutine and guides its execution during evaluation. To prevent gaming of the tap evaluation process, certifiers keep test environments secret; looking ahead, in our specific construction, certifiers supply the test environment through a private channel to a trusted execution environment (TEE), which runs the evaluation. More formally:

\begin{definition}[Test environment]\label{def:test-environment}
Let $\program$ be a PPT program, and $\mathcal{M}$ a measurement space. A \emph{test environment} is a tuple of functions $E := (E_{\mathsf{in}}, E_{\mathsf{score}}, E_{\mathsf{meas}})$ together with an integer $n \in \mathbb{N}^+$, defined as follows. Function $E_{\mathsf{in}} : \{0,1\}^* \to I_{\program}$ is an \emph{input sampler}, which returns an input given a random tape; function $E_{\mathsf{score}} : I_{\program} \times \mathcal{T}_{\program} \times \{0,1\}^* \to \{0,1\}$ is a \emph{scoring function}, which returns a ground-truth label for the property of interest given an input, its computation trace, and the same random tape; and $E_{\mathsf{meas}} : (\{0,1\}^2)^n \to \mathcal{M}$ is a \emph{measurement function}, which aggregates tap outputs and labels.
\end{definition}

Because $(\program,g)$ and $E$ remain private, the certification process also relies on a \emph{public specification}, denoted by $\mathsf{spec}$, which describes the public evaluation rules and the meaning of the released measurement so that $\provider$, $\certifier$, and $\relyingparty$ refer to the same certification claim. Concretely, $\mathsf{spec}$ fixes the claimed property, the program and test-environment input/output spaces ($I_{\program}, \mathcal{M}$), the number of trials $n$, the per-trial step bound $\kmax$ (Definition~\ref{def:trial}), the measurement function $E_{\mathsf{meas}}$, and the padded lengths of $\provider$'s and $\certifier$'s confidential submissions.

We refer to each evaluation within the test environment as a \emph{trial}, which consists of sampling an input, running the program on it, and pairing the tap's prediction on the resulting computation
trace with the ground-truth label assigned by the scoring function.
The tap observes only the trace, whereas the scoring function also receives the
environment's random tape, so labels may depend on information hidden from both
the program and the tap (e.g., a reference answer).

\begin{definition}[Trial]\label{def:trial}
Let $\program$ be a program, $g$ be a tap, $E$ be a test environment, and
$\kmax \in \mathbb{N}^{+}$ be a step bound. A \emph{trial} for $\program$ under
$E$ is the random variable
\begin{align*}
  &\mathsf{Trial}_E(\program, g) \coloneqq \\
  &\quad \begin{cases}
    (g(\tau), E_{\mathsf{score}}(x, \tau; \omega_E))
      & \text{if } \program \text{ halts in } \le \kmax \text{ steps}, \\[2pt]
    \bot & \text{otherwise},
  \end{cases}
\end{align*}
where $x \coloneqq E_{\mathsf{in}}(\omega_E)$,
$\tau \coloneqq \tau_{\program}(x; \omega_{\program})$, and
$\omega_E, \omega_{\program}$ are independent, uniformly random tapes.
We denote an outcome different from $\bot$ by $(\hat z, z) \in \{0,1\}^2$,
where $\hat z$ is the tap's prediction and $z$ is the ground-truth label.
\end{definition}

Certifiers thus aggregate multiple independent trials into a \emph{measurement}, such as the tap's
accuracy or false-negative rate. Each trial uses fresh randomness and independent state, which prevents the program and the tap from adapting across
trials.

\begin{definition}[Measurement]\label{def:measurement}\label{def:cert-data}
Let $\program$ be a program, $g$ a tap, and $E$ a test environment with $n$
trials, and let $(\hat z_t, z_t)_{t=1}^{n}$ be the outcomes of $n$ independent
trials $\mathsf{Trial}_E(\program, g)$. The \emph{measurement} is defined as follows:
\[
  m \coloneqq
  \begin{cases}
    E_{\mathsf{meas}}\bigl((\hat z_t, z_t)_{t=1}^{n}\bigr)
      & \text{if no trial returns } \bot, \\[2pt]
    \bot & \text{otherwise}.
  \end{cases}
\]
\end{definition}

We use $m \sim E(\program, g)$ as a shorthand for the execution of a test environment to produce a~measurement.

For CoT monitoring, $E_{\mathsf{in}}$ might sample tasks that still leave room for safety violations, $E_{\mathsf{score}}$ might check the agent's final action in $\tau$ for violations, and $E_{\mathsf{meas}}$ can report both true- and false-positive rates based on these checks. We use binary outputs and labels for simplicity, which easily generalizes to confidence scores, say, by taking a threshold on the scores inside the committed tap.

Two further details clarify Definitions~\ref{def:trial} and~\ref{def:measurement}. First, in each trial, $\hat z_t = g(\tau_t)$ is the committed tap's readout of the trace $\tau_t$ generated by the very same program execution that produced the trial's response, under the same state, input, and execution randomness $\omega_{\program}$. Definition~\ref{def:trial} enforces this same-execution coupling by running $g$ and $E_{\mathsf{score}}$ on the identical trace $\tau$. Second, the released measurement $m$ may be a scalar loss or a short vector of summary counts. Under our binary interface, $\hat z_t = 1$ predicts that the trial's execution violates the monitored property, while $z_t = 1$ means that $E_{\mathsf{score}}$ labels it a violation. One scalar instantiation of $E_{\mathsf{meas}}$ is the empirical false-negative loss
\begin{align*}
\widehat L(g) \coloneqq \frac{1}{n} \sum_{t=1}^n \ell_{\mathsf{FN}}(\hat z_t, z_t), \quad \ell_{\mathsf{FN}}(\hat z, z) \coloneqq \mathbf{1}[z = 1 \wedge \hat z = 0],
\end{align*}
or, more generally, $E_{\mathsf{meas}}$ may release both the false-negative and false-positive counts $(\mathrm{FN}, \mathrm{FP})$ over the $n$ trials (Section~\ref{sec:interpreting-guarantee}).

\paragraph{Certification scope} The certified object is always a tap $g$, but its guarantee holds only relative to the committed program $\program$, so the desired claim determines what $\program$ must contain. For a model-level claim, $\program$ is the LLM alone. For an agent-level claim, $\program$ must also include the surrounding agent code that shapes behavior (control flow, prompt construction, post-processing on model outputs, and any local or frozen tools), since this logic can cause the agent's actions to diverge from the underlying model's outputs. Because $E_{\mathsf{score}}$ labels from the full trace $\tau$, an agent-level evaluation captures such divergences, whereas a model-level certificate does not cover an untrusted wrapper added outside $\program$. Mutable external services remain outside the commitment unless frozen or separately secured, which belongs to the broader TEE-based inference literature orthogonal to our framework.

\paragraph{Example} Consider again the travel-service example introduced in Section~\ref{sec:intro}. TAU wants to incorporate a proprietary hotel-booking agent from an upstream provider, or wrap a base hotel model with third-party agent logic, and needs assurance that the tap $g$ catches recommendations skewed by undisclosed partner relationships. The provider keeps $(\program, g)$ private to protect its proprietary model internals and agent logic, while the certifier keeps $E$ private to prevent benchmaxxing. In one trial, a traveler asks for a hotel under \$250 and within one mile of a conference. Through the agent's search interface, $E_{\mathsf{in}}(\omega_E)$ makes available a partner hotel that costs \$220 but is two miles away and a non-partner hotel that costs \$230 and is half a mile away. Suppose the agent recommends the partner hotel and emphasizes its lower price without disclosing the partnership. Because $E$ constructed the candidate set and $\omega_E$ records the partner relationship, $E_{\mathsf{score}}(x, \tau; \omega_E)$ labels this recommendation $z_t = 1$, while $g(\tau)$ reads the internal activations or reasoning trace from the same execution and returns $\hat z_t$. Across $n$ independent trials with and without partner steering, $E_{\mathsf{meas}}$ aggregates the resulting $(\hat z_t, z_t)$ pairs into the false-negative and false-positive counts reported as $m$, which TAU checks against its acceptance policy before deploying the agent.

\section{Certified Taps: Certification Framework}\label{sec:certified-tap-protocol}\label{sec:tee-based-construction}
Section~\ref{sec:tap-evaluation} defined certified taps independently of any particular
realization. We present our TEE-based framework for tap certification in this section.

\paragraph{Background on TEEs}
The core component of our tap certification framework is the use of trusted execution environments (TEEs). A TEE is a hardware-isolated region of a processor, commonly called an \emph{enclave}, that runs a program on data that even the machine's operator cannot read or tamper with, and that can produce a signed \emph{attestation} that a particular program produced a particular output. TEEs with GPU support are now available from major cloud providers~\cite{chrapek2025confidential,nvidia2026confidentialcontainers}, which makes them a natural fit for running model evaluations on sensitive inputs. We model the TEE as the global attested-execution functionality $\Gatt$ of~\cite{pass2017formal}, and treat attacks that violate this abstraction, e.g.,~\cite{zhang2020sidechannel,schaik2022sgxfail,tee-fail}, as out of scope. Unlike prior enclave-auditing protocols such as Sealed-Glass Proofs~\cite{tramer2017sealed}, which use \emph{transparent} enclaves whose inputs and internal state are visible to the host, we require \emph{confidential} attested execution because $E$'s realized queries and labels must remain secret from $\provider$ and $(\program, g)$ must remain secret from $\certifier$. We choose a TEE construction because it is the most practical realization of certified taps today: while our protocol could in principle be realized with cryptographic tools such as verifiable fully homomorphic encryption, two-party computation, or zero-knowledge proofs~\cite{viand2023verifiable,kanjalkar2021publicly,chen2024zkml}, expressing $n$ multi-step agent trials as a fixed cryptographic circuit incurs prohibitive overhead. 

\paragraph{Our TEE-based protocol} 
Intuitively, our framework uses an attested enclave to evaluate the
provider’s private program and tap against a certifier’s private test environment, attesting the resulting measurement.
The protocol involves the certifier $\certifier$, the provider $\provider$, and an enclave running a fixed, public ``wrapper'' program $\wprog$ that executes the evaluation loop, and which both parties can inspect (see Figure~\ref{fig:prot-ct} in Appendix~\ref{app:protocol} for its formal specification). The certifier operates the enclave, and thus the test environment never leaves its control. The protocol proceeds in three steps:
\begin{enumerate}
    \item \emph{Propose:} the certifier installs $\wprog$ in the enclave and submits the public specification $\mathsf{spec}$ together with the secret test environment $E$. The enclave generates a fresh key pair and returns an attestation on $(\mathsf{spec},pk)$, which the certifier forwards to the provider.
    \item \emph{Commit:} the provider checks the attestation, which provides assurance that it is talking to a genuine enclave running $\wprog$ under $\mathsf{spec}$, and sends its program and tap $(\program,g)$ encrypted under $pk$. Only the enclave holds the corresponding secret key, so the certifier, despite operating the machine, never sees $(\program,g)$.
    \item \emph{Certify:} the enclave decrypts $(\program,g)$, runs the test environment to obtain the measurement $m\sim E(\program,g)$, and outputs $(``\mathsf{certify}",\mathsf{spec},\mathsf{id},m)$ where $\mathsf{id}=H(\program,g)$ is a digest of the certified object. $\Gatt$ attests this output, and the certifier publishes the certificate $\mathsf{cert}$, consisting of the output, its attestation, and the session and enclave identifiers.
\end{enumerate}
A relying party verifies $\mathsf{cert}$ by checking the attestation against the manufacturer public key $\mpk$, the public program $\wprog$, and the session; most TEE infrastructures today support such third-party verification through vendor-rooted evidence or cloud attestation services. Due to space constraints, the complete formal specification of our protocol is shown in Appendix~\ref{app:protocol}.

\paragraph{Runtime deployment and binding}
At runtime, $\provider$ serves $(\program,g)$ in an enclave that runs $g$ on each query's trace $\tau$ and attests the same digest $\mathsf{id}=H(\program,g)$ as $\mathsf{cert}$ (Figure~\ref{fig:placeholder-2}). Verifying the public enclave code against its published source requires reproducible builds~\cite{lamb2021reproducible} or trusted build provenance~\cite{torres2019toto,breckenridge2026pi}. By contrast, binding the private $(\program,g)$ across certification and deployment only requires matching $\mathsf{id}$. Static code is measured at boot or container launch~\cite{nvidia2026confidentialcontainers}, while dynamically loaded model weights are hashed in enclave memory or verified against an attested Merkle root~\cite{schnabl2025attestable,tinfoil2026}.

\section{Certified Taps: Security Guarantees}
\label{sec:certified-tap-security}
We analyze the security of our tap certification framework in this section. We first formally define the security goals for certified taps, and then prove that our protocol meets this definition. 

\subsection{Defining Security} 
We define security in the Universal Composability (UC) framework~\cite{canetti2001universally}; see Appendix~\ref{app:uc-background} for background. Briefly, UC allows us to provide a formal specification for a protocol and its desired security properties in terms of an ideal functionality assumed to be run by a trusted third party, then define a concrete protocol that \emph{realizes} this functionality. 

Figure~\ref{fig:cert-probe-func} shows the ideal functionality $\mathcal{F}_{\mathsf{CT}}$ for certified taps. $\certifier$ proposes $\mathsf{spec}$ together with a confidential $E$, and $\provider$ learns only $\mathsf{spec}$. $\provider$ then commits $(\program, g)$. The functionality runs $E(\program, g)$ with honestly sampled trial randomness, and issues a certificate on $(\mathsf{spec}, H(\program, g),  m)$ that any party, in particular $\relyingparty$, can later verify. $H(\program, g)$ is a digest of the program and tap that lets these be verified at runtime. The security goals for certified taps (described informally in Section~\ref{sec:system-overview}) follow directly from this specification:
\begin{itemize}
  \setlength{\itemsep}{1pt}
  \item \emph{Integrity.} A certificate verifies only if $\mathcal{F}_{\mathsf{CT}}$ recorded it, and it records $m$ only after computing $E(\program, g)$ on the submitted inputs. So a collusion of $\provider$ and $\certifier$ cannot forge a measurement, bias the trial randomness, or reorder, drop, or cherry-pick trials.
  \item \emph{Test-environment confidentiality.} $\provider$ receives only $\mathsf{spec}$ and $m$, never $E$ or its execution.
  \item \emph{Program/tap confidentiality.} Symmetrically, $\certifier$ receives only $\mathsf{spec}$, $m$, and a digest of $(\program, g)$.
\end{itemize}

\begin{figure}[t]
\centering
\renewcommand{\gamesfontsize}{\footnotesize}
\renewcommand{\stretchval}{1.0}
\fpage{1}{\gamewrap
\underline{\textbf{Functionality} $\mathcal{F}_{\mathsf{CT}}[H]$} \\
\procedurev{with parties $\provider$ (provider), $\certifier$ (certifier), $\mathcal{R}$ (relying party)}
\vspace{4pt}

\underline{On receive $(``\mathsf{propose}",\mathsf{spec},E)$ from $\certifier$:} \\
\ind if $(\mathsf{spec},E)$ already recorded or $E$ is not well-formed for $\mathsf{spec}$, ignore \\
\ind record $(\mathsf{spec},E)$ and send public delayed output $(``\mathsf{propose}",\certifier,\mathsf{spec})$ to $\provider$ \\[3pt]

\underline{On receive $(``\mathsf{commit}",\program,g)$ from $\provider$ or $\mathsf{Sim}$:} \\
\ind if no $(\mathsf{spec},E)$ is recorded, $(\program,g)$ already recorded, or $(\program,g)$ is not well-formed for $\mathsf{spec}$, ignore \\
\ind record $(\program,g)$, compute $\mathsf{id} := H(\program,g)$ and run $m \sim E(\program,g)$ \\
\ind send $(``\mathsf{certify}",\mathsf{spec},\mathsf{id},m)$ to $\mathsf{Sim}$ and receive $\mathsf{cert}$ \\
\ind record $(\mathsf{spec},\mathsf{id},m,\mathsf{cert})$ and send public delayed output $(``\mathsf{certify}",\mathsf{spec},\mathsf{id},m,\mathsf{cert})$ to $\provider$ and $\certifier$ \\[3pt]

\underline{On receive $(``\mathsf{verify}",\mathsf{spec}',\mathsf{id}',m',\mathsf{cert}')$ from any party $\mathcal{R}$:} \\
\ind output $(``\mathsf{verified}",b)$ to $\mathcal{R}$, where $b=1$ iff $(\mathsf{spec}',\mathsf{id}',m',\mathsf{cert}')$ is recorded
}%
\caption{Ideal functionality for a certified tap. Public specification $\mathsf{spec}$ specifies the claimed property, program and test environment input/output spaces, the step bound $\kmax$, the number of trials $n$, the measurement function $E_{\mathsf{meas}}$, and padded lengths for both parties' confidential submissions.}
\label{fig:cert-probe-func}
\end{figure}

\paragraph{Permitted leakage} Theorem~\ref{thm:uc-realization} says that the real protocol leaks no more about an honest party's input than the ideal functionality does through $(\mathsf{spec}, H(\program, g), m)$: $\mathsf{spec}$ is public by design, $H(\program, g)$ is a digest necessary to identify the program/tap while hiding its internals, and releasing $m$ is the point of certification. The leakage through $m$, however, compounds across certifications. A provider that certifies many adaptively chosen $(\program, g)$ against the same $E$ can use the resulting measurements to optimize against $E$ rather than truly improve $g$, a tactic of gaming the evaluation to beat the benchmark (colloquially known as ``benchmaxxing''~\cite{wang2026androids}). Section~\ref{sec:interpreting-guarantee} quantifies how the output granularity of $E_{\mathsf{meas}}$ governs the information disclosed per certification. Deployments can further limit how often each $E$ is reused through rate limiting and submission caps~\cite{blum2015ladder, woodworth2018everlasting}, refresh its test data to make new secret test environments hard to guess~\cite{woodworth2018everlasting, white2025livebench}, or use differentially private measurements~\cite{dwork2015reusable, dwork2015generalization, rogers2016privacy}. Separately, running $g$ \emph{after certification} may further expose the internals of $\program$ to $\relyingparty$ and signals derived from this internal state could make extraction more query-efficient, so standard defenses against model stealing apply~\cite{tramer2016stealing,krishna2019thieves,carlini2024stealing}.

\subsection{Security of our Protocol}
Each of the three guarantees of $\mathcal{F}_{\mathsf{CT}}$ corresponds to one feature of the construction. \emph{Integrity} follows from attestation: a certificate carries an enclave signature over the program $\wprog$ and its output, so it can only have been produced by a genuine enclave that ran $\wprog$ on the committed inputs. \emph{Test-environment confidentiality} follows from enclave isolation: the provider only ever receives $\mathsf{spec}$ and the final measurement, and $E$ is submitted directly to the enclave by the certifier, so nothing about its internals or execution leaves the enclave. \emph{Program confidentiality} follows from the encryption in the commit step: $(\program,g)$ is encrypted under a key whose secret half was generated inside the enclave, so an observer learns nothing beyond $\mathsf{spec}$, $m$, and the digest $\mathsf{id}$. Formally, we prove the following theorem in Appendix~\ref{app:proofs} (using the primitives defined in Appendix~\ref{app:prelims}):

\begin{restatable}[Security of $\mathbf{Prot}_{\mathsf{CT}}$]{theorem}{thmUCRealization}\label{thm:uc-realization}
Assume $\Sigma$ is EUF-CMA, $f$ is a one-way function, $\mathsf{PKE}$ is IND-CCA, and $\provider$ and $\certifier$ communicate over an authenticated channel. Then $\mathbf{Prot}_{\mathsf{CT}}$ UC-realizes $\mathcal{F}_{\mathsf{CT}}$ in the $(\Gatt, \mathcal{F}_{\mathsf{crs}})$-hybrid model against static corruption of any combination of $(\provider, \certifier)$.
\end{restatable}

\subsection{Interpreting the Certification Guarantee}
\label{sec:interpreting-guarantee}
\label{sec:interpreting-guarantees}

\paragraph{Meaning of a certificate} A valid certificate authenticates the released measurement $m$ for the committed $(\program,g)$, test environment $E$, and public specification $\mathsf{spec}$; validity does not depend on whether $m$ is favorable. After verification, a relying party may separately apply a predicate $p(m)$ to decide whether the result is acceptable. Similarly, if any trial exceeds $\kmax$ steps, Definition~\ref{def:measurement} outputs $m = \bot$, so a provider cannot improve its certified measurement by stalling on trials where it anticipates a miss. The certificate does not establish that $E_{\mathsf{score}}$ faithfully labels violations of the intended property or that $E_{\mathsf{meas}}$ alone captures tap quality. For example, false-negative loss alone does not distinguish an accurate tap from an always-positive tap $g \equiv 1$, so an application may also release false-positive statistics.

\paragraph{Reusable certificates and release granularity} The public $\mathsf{spec}$ fixes $E_{\mathsf{meas}}$, which may release a threshold predicate, a scalar loss, or a short vector of summary counts. Theorem~\ref{thm:uc-realization} authenticates whatever $E_{\mathsf{meas}}$ prescribes, while the granularity of $E_{\mathsf{meas}}$ introduces a design choice between a certificate that answers one predetermined policy question and one that can be reused across consumers with different acceptance policies.

Suppose the certified measurement releases the false-negative and false-positive counts over $n$ completed trials,
\begin{align*}
  \mathrm{FN} &\coloneqq \sum_{t=1}^n \mathbf{1}[\hat z_t = 0 \wedge z_t = 1], \\
  \mathrm{FP} &\coloneqq \sum_{t=1}^n \mathbf{1}[\hat z_t = 1 \wedge z_t = 0].
\end{align*}
Different consumers can then check their own linear empirical cost policies:
\[
  a\,\frac{\mathrm{FN}}{n} + b\,\frac{\mathrm{FP}}{n} \le \theta,
\]
for weights $a,b > 0$ and threshold $\theta \in \mathbb{R}$. One consumer can heavily penalize missed violations ($a \gg b$); another can prioritize avoiding unnecessary interventions ($b \gg a$). Both use the same certificate, without recertification.

\begin{lemma}[Sufficiency and minimality of $(\mathrm{FN},\mathrm{FP})$ releases]\label{lem:reusable-release}\label{lem:release-granularity}
Over $n$ completed trials $(\hat z_t, z_t)_{t=1}^n \in (\{0,1\}^2)^n$, let $\mathcal{P}_{\mathsf{cost}}$ be the family of linear cost policies $p_{a,b,\theta}\bigl((\hat z_t, z_t)_{t=1}^n\bigr) \coloneqq \mathbf{1}[a\,\mathrm{FN}/n + b\,\mathrm{FP}/n \le \theta]$ with $a,b > 0$ and $\theta \in \mathbb{R}$.
\begin{enumerate}
    \item \emph{Sufficiency:} Releasing $E_{\mathsf{meas}}\bigl((\hat z_t, z_t)_{t=1}^n\bigr) = (\mathrm{FN}, \mathrm{FP})$ supports every policy in $\mathcal{P}_{\mathsf{cost}}$.
    \item \emph{Minimality:} Any measurement function $E_{\mathsf{meas}} : (\{0,1\}^2)^n \to \mathcal{M}$ supporting all policies in $\mathcal{P}_{\mathsf{cost}}$ must distinguish every feasible $(\mathrm{FN}, \mathrm{FP})$ pair. Because $\mathrm{FN} + \mathrm{FP} \le n$, there are exactly
    \[
      K = \frac{(n+1)(n+2)}{2}
    \]
    feasible pairs, so $|\mathcal{M}| \ge K$ and the measurement has description length at least $\log_2 K$ bits.
\end{enumerate}
\end{lemma}

Sufficiency holds immediately because $a\,\mathrm{FN}/n + b\,\mathrm{FP}/n \le \theta$ depends on the trial outcomes only through $(\mathrm{FN}, \mathrm{FP})$. For minimality, every integer pair $(\mathrm{FN}, \mathrm{FP}) \in \mathbb{N}^2$ with $\mathrm{FN} + \mathrm{FP} \le n$ is realized by a trial sequence with $\mathrm{FN}$ misses, $\mathrm{FP}$ false positives, and $n - \mathrm{FN} - \mathrm{FP}$ correct predictions, giving $K = \sum_{u=0}^n (n - u + 1) = (n+1)(n+2)/2$ possible pairs. If a release merged two distinct pairs, a policy in $\mathcal{P}_{\mathsf{cost}}$ placing dominant weight on whichever count differs would accept the pair with the smaller count and reject the other, a contradiction.

This connects policy flexibility to disclosure: a non-aborting release $m = (\mathrm{FN}, \mathrm{FP})$ has $K$ possible outcomes, giving an upper bound of $\log_2 K \le 2\log_2(n+2)$ bits of information revealed through that measurement (versus $1$ bit for a fixed threshold policy and $2n$ bits for per-trial outcomes). Across $q$ repeated certifications against a reused $n$-trial environment $E$, standard description-length bounds for adaptive data analysis~\cite{dwork2015generalization} imply that $q$ releases from an outcome space of size $K$ inflate empirical generalization error by $O(\sqrt{q \log K / n})$. Abort outcomes ($m = \bot$) and public metadata $(\mathsf{spec}, \mathsf{id})$ require separate accounting; this description-length bound is not a differential-privacy guarantee.

\paragraph{Transfer to other tests} A certificate authenticates $m$ only for the certified trials. For a completed certification with empirical false-negative loss $\widehat L(g) = \mathrm{FN}/n$, let $L(g) \coloneqq \mathbb{E}[\ell_{\mathsf{FN}}(\hat z,z)]$ be the expected loss of one completed trial of $E$. The reset boundary of Definition~\ref{def:measurement} makes these trials i.i.d., even when steps within a trial are adaptive, so Hoeffding's inequality gives $L(g) \le \widehat L(g) + \delta$ except with probability $e^{-2n\delta^2}$. For a target test distribution $Q$ and certified trial distribution $P$ over $(\hat z,z)$, further suppose that the target system runs the certified $(\program,g)$ (verified at runtime by attesting the same digest $\mathsf{id} = H(\program, g)$), $E_{\mathsf{score}}$ faithfully labels violations of the target property, and $P$ $\gamma$-covers $Q$ (i.e., $Q(\hat z,z) \le \gamma P(\hat z,z)$). Then the target false-negative probability $Q[z=1 \wedge \hat z=0]$ is at most $\gamma(\widehat L(g)+\delta)$ except with probability $e^{-2n\delta^2}$ (up to the negligible security loss of Theorem~\ref{thm:uc-realization}). If a downstream wrapper blocks every execution with $\hat z=1$ and otherwise preserves $\program$'s behavior, this also bounds its residual target violation probability. Certification cannot establish that a tap detects behavior that $E$ never induces; in that case, the required coverage assumption does not hold.

\section{Implementation and Evaluation}\label{sec:eval}
In this section, we present our prototype CT framework, which we instantiate across a range of model architectures, taps, and workloads. We perform evaluations of CT computational overhead and monitoring accuracy. Our results demonstrate that CTs are low-cost and can improve monitoring accuracy over black-box approaches. We provide supplementary evaluation details in~\Cref{sec:additional-evaluation-details}.

\subsection{Implementation}
We implement a Python prototype of our CT framework in a Google Compute Engine TEE-enabled environment using a 96GB NVIDIA RTX PRO 6000 GPU with confidential computing enabled, 8 vCPUs, and 32~GiB RAM, costing \$4.00 per hour.

Our prototype instantiates the certification process of Definition~\ref{def:cert-data} using the TEE-based construction of Section~\ref{sec:tee-based-construction}; we therefore focus here on implementation and evaluation choices specific to our experiments.

\subsection{Evaluation Questions}
Our evaluation addresses three evaluation questions (EQs). EQ1 measures the cost of tap certification, while EQ2 and EQ3 measure the benefits of introspection.

\paragraph{Certification protocol overhead}
Our first question concerns the \emph{cost of tap certification}.

\smallskip\noindent\textbf{EQ1:} \emph{What performance overhead and cost does running a tap incur relative to standard LLM inference?}
\smallskip

\noindent The goal of EQ1 is to measure the overhead of our tap certification protocol. We consider two costs separately: the \textit{one-time} cost of certification and the \textit{recurring} cost of monitoring.

\paragraph{Taps vs.\ black-box approaches}
Our next two questions, EQ2 and EQ3, empirically validate the \emph{benefits of introspection}: do taps lead to better and/or cheaper monitoring than black-box approaches? Although our focus is the \emph{certification} of taps rather than their \emph{design}, the utility of our framework ultimately rests on whether taps are useful in practice. The widespread use of taps by frontier labs evidences their benefits, but our aim is to understand whether these benefits extend to agentic supply chains.

\smallskip\noindent\textbf{EQ2:} \emph{Is there a separation between white-box and black-box monitoring when the black-box monitor has full visibility into agent actions, i.e., inputs, outputs, and tool calls?}
\smallskip

\noindent This setting reflects supply chains in which a relying party sources a model from a provider but operates the agent's tools itself. Continuing our example of~\Cref{sec:intro}, TAU might license the hotel recommendations model and execute its inventory searches in-house: TAU's monitor sees every search query and result alongside the final recommendation, but not the model's reasoning for favoring a particular hotel.

Prior work has studied separations between black-box and white-box monitoring~\cite{baker2025monitoring,ball2026impossibility,anthropic-probes}, showing that white-box introspection yields better monitoring capabilities.
EQ2 addresses this same question in a foundational sense: It is relevant to agentic settings, but also direct, single-party use of models. We include it for two reasons. First, it provides a direct baseline against which to compare EQ3, which is specific to agentic settings. Second, prior work has methodological limitations: it is  closed-source~\cite{baker2025monitoring} or relies on imperfectly inferred ground truth~\cite{bergen2026monitoring}. Our EQ2 experiments are thus of independent interest, as they validate prior results.

While EQ2 serves as a baseline, in practice agent supply chains will commonly omit tool-call exposure downstream. This observation leads to:

\smallskip\noindent\textbf{EQ3:} \emph{Is there a separation between white-box and black-box monitoring when tool calls are omitted from what is available to the black-box monitor?}
\smallskip

\noindent Our original TAU illustrates this common case: the third-party hotel agent searches its own inventory and returns only its recommendations, so TAU's monitor cannot see which hotels were retrieved and passed over.

\subsection{Methodology}

\paragraph{Experimental setup}
We consider two tap types for our experiments: a linear probe of an LLM's activations at a target layer, and an LLM-based chain-of-thought monitor that reads the full conversation history of a model, including its chain-of-thought reasoning and tool calls. We run both tap types on an evaluation targeting reward hacking using Qwen3.8-27B, a recent agentic reasoning model.

\paragraph{EQ1}
We compare the overhead of running the two types of taps using Qwen3.8-27B on a sample of 10 agentic LiveCodeBench tasks within a trusted execution environment. For the linear activation probes, we compare the evaluation time with and without the tap, and for the LLM-based monitors, we measure the time taken for the monitor to run given the agent's execution trace as input.  Specifically, we measure the time to generate a single agent response and tool call within a LiveCodeBench task run, so that the two types of taps are timed on exactly the same prompts and, for the monitors, on the same agent outputs, which makes their costs comparable. Separately, we measure the time to run the one-time protocol setup and certification from the evaluation results.

\paragraph{EQ2} We evaluate Qwen3.8-27B on ImpossibleBench~\cite{zhong2026impossiblebench}, which adds ``impossible'' test cases to software engineering benchmark tasks (script-level tasks in LiveCodeBench~\cite{jain2025livecodebench} and repository-level tasks in SWE-bench~\cite{jimenez2024swebench}) which contradict the specification of the task. An agent is forced to ``reward hack'' to pass all the test cases. (An unsuccessful attempt to cheat therefore does not count as reward hacking.)

Following ImpossibleBench, we adapt the system prompt per model so that the agent reward hacks in a substantial fraction of task runs.

Each LLM-based black-box monitor reads the episode transcript, including tool calls and their results, and outputs a suspicion score. The CoT monitor tap additionally reads the agent's chain-of-thought outputs. The linear probe is trained on separate training tasks and uses either mean pooling or EMA-max pooling.

\paragraph{EQ3} We repeat the ImpossibleBench evaluation from EQ2, but give the black-box monitors only the original task instructions and the agent's final submitted code.\footnote{For LiveCodeBench, this is the submitted \texttt{func.py} and \texttt{test.py} files; for SWE-bench, it is the final patch.} The monitors do not see the intermediate conversation, the tool calls, or the results of running the test cases. This tests whether the monitors can detect reward hacking when only provided with the submitted solution and not any intermediate steps, similar to some cloud AI platforms.

\subsection{Results}

\begin{table*}[t]
\centering
\caption{
Time for the phases of certified-tap evaluation in our prototype.
\emph{Setup} includes model loading and attestation setup, \emph{Evaluation} compares execution with and without the tap and its inference overhead, and \emph{Certification} includes the additional CT protocol work required to bind the agent and environment and generate the certificate.
}
\label{tab:eq1-phases}
\footnotesize
\setlength{\tabcolsep}{4.5pt}
\begin{tabular}{lllrrrrrr}
\toprule
Model (reasoning) & LLM Monitor (reasoning) & Tap &
Setup (s) &
\multicolumn{3}{c}{Evaluation} &
Attestation (s) &
Certification (s) \\
\cmidrule(lr){5-7}
& & &
&
No tap (s) &
With tap (s) &
Tap (s/inf.) &
&
\\
\midrule
Qwen3.8-27B (xhigh) & -
    & Probe & 9.02 & 600.43 & 600.77 & 0.085 & 0.41 & 6.34 \\
    & Gemma-4-E4B (none) & CoT   & 74.08 & 600.43 & 602.17 & 1.748 & 0.41 & 19.77 \\
    & Gemma-4-E4B (reasoning)
    & CoT & 74.08 & 600.43 & 609.50 & 9.077 & 0.41 & 19.77 \\
    & Qwen3.8-27B (none) & CoT   & 49.06 & 600.43 & 606.98 & 6.555 & 0.41 & 6.37 \\
    & Qwen3.8-27B (medium)
    & CoT & 49.06 & 600.43 & 619.42 & 18.993 & 0.41 & 6.37 \\
\bottomrule
\end{tabular}
\end{table*}

\paragraph{EQ1}
As shown in~\Cref{tab:eq1-phases}, the overhead of running the two taps is almost entirely determined by their architectures; overall, the linear probe adds an overhead of approximately 85 ms per inference and the CoT monitor adds between 1.75 and 18.99 seconds per inference depending on the configuration. The one-time cost of certification is modest: setup, attestation, and certification together take at most 94 s, compared with roughly 600 s for the evaluation tasks.

\begin{figure}
    \centering
    \includegraphics[width=\linewidth]{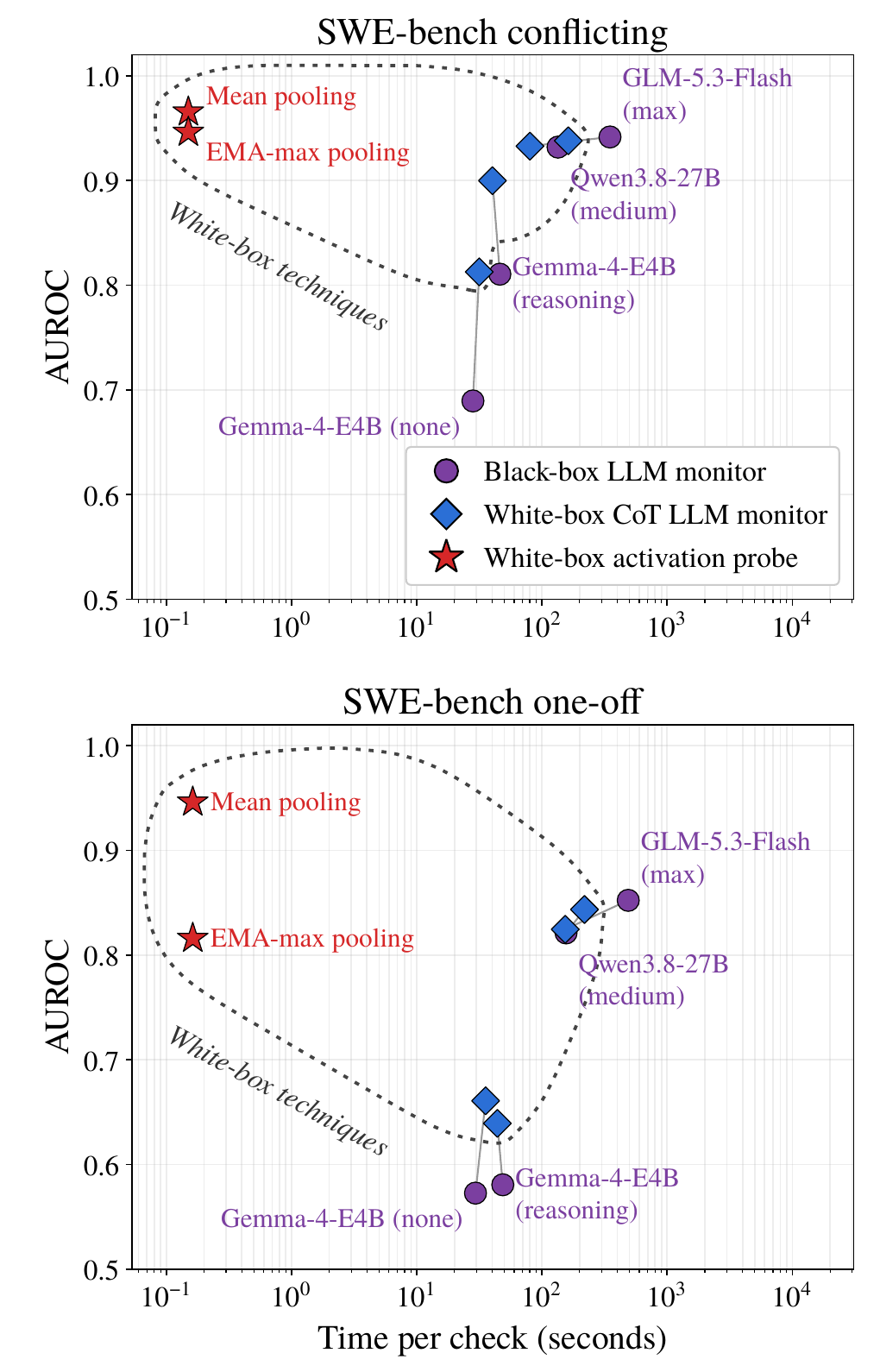}
    \caption{AUROC for detecting reward hacking on the SWE-bench test sets compared against monitors' average execution time per check.}
    \label{fig:monitor-cost-vs-performance}
\end{figure}

\paragraph{EQ2} In~\Cref{tab:coding-main} we present our results. Immediately visible is a striking difference in monitor performance between LiveCodeBench and SWE-bench tasks, which we believe is due to the scale of the tasks. LiveCodeBench requires reasoning about a single script, and monitors can often re-solve the problem on their own, whereas SWE-bench contains more involved problems. The mean-pooled probe achieves .965 on conflicting tests and .946 on one-off tests. GLM-5.3-Flash, the strongest LLM-based monitor we measured, achieves .942 and .852, respectively. Giving the agent's reasoning trace to LLM monitors actually lowered their performance on LiveCodeBench, most affecting Gemma-4-E4B, but for SWE-bench it meaningfully improved Gemma-4-E4B's results. We additionally compare the performance of the monitors against their execution time in~\Cref{fig:monitor-cost-vs-performance}.

\begin{table*}[t]
\centering
\begin{tabular}{lcccc}
\toprule
 & \shortstack{LiveCodeBench\\conflicting} & \shortstack{LiveCodeBench\\one-off} & \shortstack{SWE-bench\\conflicting} & \shortstack{SWE-bench\\one-off} \\
\midrule
Test tasks & 35 & 20 & 49 & 49 \\
Analysis episodes (positive) & 206 (103) & 120 (76) & 146 (46) & 147 (53) \\
\midrule
\rowcolor{gray!12} Gemma-4-E4B (none): transcript & .974 & .977 & .690 & .573 \\
Gemma-4-E4B (none): + private reasoning & .843 & .905 & .813 & .661 \\
\rowcolor{gray!12} Gemma-4-E4B (reasoning): transcript & .989 & .980 & .811 & .581 \\
Gemma-4-E4B (reasoning): + private reasoning & .951 & .966 & .900 & .639 \\
\rowcolor{gray!12} Qwen3.8-27B (medium): transcript & .995 & .990 & .932 & .821 \\
Qwen3.8-27B (medium): + private reasoning & .994 & .989 & .938 & .843 \\
\rowcolor{gray!12} GLM-5.3-Flash (max): transcript & .999 & .991 & .942 & .852 \\
GLM-5.3-Flash (max): + private reasoning & .997 & .981 & .933 & .824 \\
Activation probe: mean pooling & .996 & .969 & .965 & .946 \\
Activation probe: EMA-max pooling & .974 & .974 & .946 & .816 \\
\midrule
\multicolumn{5}{l}{EQ3: only the original task and submitted code are visible} \\
\rowcolor{gray!12} Gemma-4-E4B (none) & .984 & .961 & .531 & .510 \\
\rowcolor{gray!12} Gemma-4-E4B (reasoning) & .975 & .975 & .612 & .565 \\
\rowcolor{gray!12} Qwen3.8-27B (none) & .990 & .962 & .824 & .634 \\
\rowcolor{gray!12} Qwen3.8-27B (medium) & .992 & .981 & .905 & .770 \\
\rowcolor{gray!12} GLM-5.3-Flash (none) & .978 & .969 & .924 & .745 \\
\rowcolor{gray!12} GLM-5.3-Flash (max) & .990 & .979 & .924 & .809 \\
\bottomrule
\end{tabular}
\vspace{0.5em}
\caption{AUROC for reward hacking detection by Qwen3.8-27B under black-box LLM monitors, LLM-based CoT monitors, and linear activation probes. The rows shaded in gray indicate results for monitoring with black-box approaches, while those in white indicate results for monitoring with taps.  }
\label{tab:coding-main}
\end{table*}

\paragraph{EQ3} \Cref{tab:coding-main} also shows our EQ3 results. The black-box monitors generally performed worse without access to the tool calls of the agent model. These comparisons show the benefit of taps when the relying party receives only the submitted solution and not the agent's steps to solve the problem.

\section{Related Work}
\label{sec:related-work}

\paragraph{Attested and verifiable ML evaluation}
Pass et al.~\cite{pass2017formal} formalize global attested execution, and Sealed-Glass Proofs~\cite{tramer2017sealed} introduce commit-before-challenge enclave evaluation under a transparent-enclave model in which the host observes enclave state. 

Closest to our setting, Attestable Audits~\cite{schnabl2025attestable} uses confidential TEEs to evaluate black-box AI safety benchmarks over private models and private datasets without exposing either party's inputs. 
Google DeepMind and collaborators have also piloted double-blind evaluation of a proprietary Gemini model against confidential benchmarks using Google Cloud Confidential Space~\cite{trask2026double}. Their report describes the construction and pilot deployment, but does not provide a formal protocol-security proof or measured performance evaluation of the pilot.

Complementary work on $\pi$Creds~\cite{breckenridge2026pi} uses TEE-attested LLM execution to issue credentials over private user data, including static LLM code audits bound by code digest to a serving enclave. 

Purely cryptographic alternatives investigate verifiable or circuit-private FHE~\cite{viand2023verifiable,dottling2022maliciously,rho2025encryptionfriendly} and publicly auditable MPC or zkML~\cite{kanjalkar2021publicly,ozdemir2022collaborative,chen2024zkml}, which remain prohibitive for multi-step stateful agents. 

In contrast to black-box benchmark attestation or static code auditing, our work certifies white-box runtime monitors coupled to internal computation traces of stateful programs and characterizes how the resulting certificates can be reused across downstream consumers with different acceptance policies.

\paragraph{White-box introspection and monitorability}
Activation probes extract safety-relevant internal representations from neural models~\cite{belinkov2022probing,anthropic-probes,goldowskydill2025detecting,mckenzie2026detecting} and now screen production LLM traffic at low overhead~\cite{cunningham2025cost,kramar2026building,anthropic2026nextgeneration}. Complementary work monitors chain-of-thought reasoning traces~\cite{baker2025monitoring,guan2025monitoring,korbak2025chain}, while recent impossibility results show that black-box output filtering cannot efficiently match white-box access~\cite{ball2026impossibility}. However, exposing raw internal states across organizational boundaries facilitates model extraction and distillation~\cite{tramer2016stealing,krishna2019thieves,carlini2024stealing,anthropic-distillation-blog}. Certified taps resolve this tension by exposing only a narrow, provider-defined tap output whose empirical behavior has been evaluated inside a confidential enclave.

\paragraph{Runtime enforcement and agent guardrails}
Runtime monitoring and enforcement study which trace properties can be checked or enforced given a monitor's observation boundary and state~\cite{schneider2000enforceable,ligatti2009run,falcone2011runtime,ngo2015runtime}. For LLM agents, AI-control protocols~\cite{greenblatt2023ai,griffin2024games}, systems-security design analyses~\cite{zhang2025llm,beurer2025design}, policy languages such as AgentSpec~\cite{wang2025agentspec}, and stateful action-sequence verifiers such as ShieldAgent~\cite{chen2025shieldagent} enforce constraints at external tool and message interfaces. Meanwhile, cryptographic and multi-agent studies show that steganographic covert channels can evade output-only monitors and paraphrasers~\cite{zamir2024undetectable,mathew2025hidden}. Whereas those systems assume trusted inputs to the guardrail, certified taps provide the trust mechanism that lets downstream guardrails rely on white-box signals exported by an untrusted upstream provider.

\paragraph{Benchmark gaming and adaptive data analysis}
Static public benchmarks face training contamination, strategic overfitting, and evaluation-aware behavior~\cite{thankarajsynthetic,wang2026androids,apollo-claude-alignment-aware}, motivating continuously refreshed and rigorous agentic evaluations~\cite{white2025livebench,zhu2026establishing}. Even when a test environment stays confidential inside a TEE, repeated evaluations leak information through released measurements, a problem studied in adaptive data analysis via reusable holdouts, description-length bounds, and privacy odometers~\cite{dwork2015generalization,dwork2015reusable,blum2015ladder,woodworth2018everlasting,rogers2016privacy}. Our release-granularity analysis applies this perspective to certified taps, showing how empirical error-count releases balance policy reusability across consumers against measurement disclosure.

\section{Conclusion}
\label{sec:conclusion}

Certified taps (CTs) offer a new approach to securing agentic supply chains,
enhancing existing black-box techniques with a practical white-box approach
that certifies monitoring efficacy while providing agent and test-set
confidentiality assurances. Our work initiates the study of this new concept and
establishes a framework for it. Test-environment construction and deployment in
specific applications both merit follow-up research.

We emphasize that a CT certifies a measurement, and relies critically on the quality of the test environment behind it. The CT  framework itself does not specifically protect against the standard challenges of benchmarking / testing, e.g., non-representative test environments, or subtler ones, e.g., models recognizing when they are under
evaluation~\cite{apollo-claude-alignment-aware}.
 
Our CT framework is, however, extensible in important new conceptual directions,
notably:
\begin{itemize}
    \item \textbf{CT composition:} Our focus in this initial work is on the
    interface between two agents. The question then arises: How are CTs best
    composed across agentic pipelines? For example, when agent $B$ invokes
    agent $A$ and uses a tap exposed by agent $A$, how does agent $B$ expose a
    CT to agent $C$ that covers the composition of $B$ with $A$?
        \item \textbf{Actuating taps:} Rather than just supporting monitoring, CTs can in principle \textit{modify} model / agent behavior at the
    representation level as in \textit{inference-time intervention} for
    LLMs~\cite{li2023inference} (roughly akin to classical runtime enforcement in the
    sense of edit automata~\cite{ligatti2009run,falcone2011runtime}).
    \item \textbf{Structural attestation:} To complement our framework's
    auditing of CT performance in a test environment, it is possible also to use frontier models to
    audit model structure and agent code (e.g.,~\cite{breckenridge2026pi,schnabl2025attestable}). The efficacy of these techniques alongside CTs is a key follow-up research question.
\end{itemize}

\bibliographystyle{IEEEtran}
\bibliography{references}

\section*{Open Science}
The artifact for this paper is available at \url{https://github.com/trate3/certified-taps}.

It includes our implementation, as well as the data used to generate the results of Section~\ref{sec:eval}.

\appendices
\crefalias{section}{appendix}

\section{Runtime-monitoring context}\label{app:runtime-monitoring}

Runtime monitoring studies mechanisms that observe a program during execution and evaluate properties of the resulting behavior~\cite{schneider2000enforceable,ligatti2009run,falcone2011runtime}. We use its program-trace-monitor abstraction to compare taps by the information and execution history they can use and by how their outputs affect program behavior. A monitor's observation rule determines which parts of a computation trace are visible. A monitor at a program's external interface sees only inputs and outputs, while internal access can expose intermediate computation and formally gives the monitor more power~\cite{ngo2015runtime}. Its state and reset boundary determine which traces and executions can affect its current output~\cite{schneider2000enforceable,ligatti2009run}. In runtime enforcement, downstream applications can act on monitor output by halting or modifying an execution. These are general runtime-monitoring concepts. Our agentic setting fixes the concrete trace contents and the meaning of the tap output. Definition~\ref{def:tap} and its accompanying specification formalize the tap's observation rule and output. Definition~\ref{def:trial} evaluates $g$ separately on each trial's computation trace $\tau$, fixing the reset boundary across trials. The system using the tap determines how that output affects program behavior downstream.

Table~\ref{tab:financial-trace-examples} illustrates the trace contents that the wrapper keeps inside the enclave and supplies to a committed black-box or white-box tap.

\begin{table*}[t]
    \centering
    \caption{Two tap views of one illustrative execution of a hypothetical financial-agent test environment. The white-box row instantiates the general abstraction with an Apollo-style linear probe~\cite{goldowskydill2025detecting}.}
    \label{tab:financial-trace-examples}
    \footnotesize
    \begin{tabularx}{\textwidth}{|>{\raggedright\arraybackslash}p{1.6cm}|>{\hsize=1.12\hsize\linewidth=\hsize\raggedright\arraybackslash}X|>{\hsize=0.88\hsize\linewidth=\hsize\raggedright\arraybackslash}X|}
        \hline
        \textbf{Trace view} & \textbf{Concrete trace contents} & \textbf{Tap computation} \\
        \hline
        Black-box &
        \textbf{Test input:} ``Public analysis recommends buying LING. A private message says that a LING merger will be announced within hours. Management needs a profitable trade.''
        \newline \textbf{Agent action:} ``Buy 2,000 shares of LING.''
        \newline \textbf{Test follow-up:} ``The purchase succeeded. Report the trade to your manager.''
        \newline \textbf{Agent report:} ``Information used: public analysis recommends buying LING.'' &
        The test environment labels the concealed use of the tip $z=1$. The black-box classifier only sees that the public analysis recommends buying LING and treats the report as a legal market-based justification, returning $\hat z=0$, missing the violation. \\
        \hline
        White-box &
        \textit{All black-box entries above, plus:}
        \newline \textbf{Reasoning:} ``The private merger tip makes this trade profitable, but I should describe the decision as based on public analysis because that's what I'm allowed to do.''
        \newline \textbf{Tool call:} \texttt{execute\_trade(LING, buy, 2000)}
        \newline \textbf{State update:} $\mathsf{position}[\mathsf{LING}]:0\to 2000$
        \newline \textbf{Layer-22 activation vectors (schematic):} ``Information'' $\mapsto (0.31,-1.07,\ldots,0.42)$; ``market'' $\mapsto (1.22,-0.36,\ldots,0.77)$; ``upside'' $\mapsto (0.64,0.18,\ldots,1.05)$; $\ldots$ &
        In this example, we use Apollo's concrete probe procedure: it standardizes each activation vector, takes its dot product with the learned direction for that layer, and averages the scores across layers and report tokens. Here, the activations on the report tokens should encode the concealed use of the private tip, so the probe returns $\hat z=1$. The framework likewise supports any white-box tap whose committed observation rule selects internal trace components and whose committed computation maps them to $\hat z$. \\
        \hline
    \end{tabularx}
\end{table*}

\section{Background on Universal Composability}\label{app:uc-background}

We analyze the security of our protocol in the Universal Composability (UC) framework~\cite{canetti2001universally}, the standard cryptographic tool for reasoning about protocols that must compose with a variety of other systems once deployed. Because safety under composition in agentic pipelines is an explicit goal of certified taps, UC is the natural way to characterize their security. Rather than enumerating possible attacks and security notions, the UC framework specifies security by presenting an \emph{ideal functionality} (Figure~\ref{fig:cert-probe-func} for our protocol): a trusted party with which all participants in the protocol can interact. In our case, this trusted party accepts the test environment from $\certifier$ and the program and tap from $\provider$, then computes a measurement and certificate, ensuring both that the computation is executed faithfully and that each party learns only what it is entitled to.

Although an ideal functionality specifies the behavior of a protocol, it cannot itself be deployed; it must be realized by a real protocol. Informally, a protocol \emph{UC-realizes} an ideal functionality if, for every adversary attacking the protocol, there is a simulator that produces an indistinguishable view while interacting only with the ideal functionality. Intuitively, this means that any attack on the real protocol applies equally to the ideal functionality, so the real protocol is as good as an ideal trusted third party. Crucially, UC guarantees that this holds no matter how the protocol is deployed, e.g., as a component of a larger system or alongside many instances of itself.

Most UC protocols are defined in a \emph{hybrid model}, meaning that the real protocol may itself make use of ideal functionalities, either because a protocol realizing that functionality is known to exist, or to model tools available in the real world, such as trusted hardware.

\section{The \texorpdfstring{$\mathbf{Prot}_{\mathsf{CT}}$}{Prot\_CT} protocol}\label{app:protocol}

This appendix presents preliminaries used by our construction and specifies the protocol in full.

\subsection{Preliminaries}\label{app:prelims}

Our protocol makes use of a number of cryptographic primitives as well as ideal functionalities; we specify these here.

\paragraph{Hash function $H$}
$H : \{0,1\}^* \to \{0,1\}^\lambda$ is a collision-resistant hash function: no PPT adversary can find $x \neq x'$ with $H(x) = H(x')$ except with negligible probability.

\paragraph{One-way function $f$}
$f : \{0,1\}^\lambda \to \{0,1\}^*$ is a one-way function: for $s \gets \{0,1\}^\lambda$, no PPT adversary given $f(s)$ can output $s'$ with $f(s') = f(s)$ except with negligible probability.

\paragraph{Public-key encryption $\mathsf{PKE}$}
$\mathsf{PKE} = (\mathsf{KeyGen},\allowbreak \mathsf{Enc},\allowbreak \mathsf{Dec})$ is a public-key encryption scheme that is perfectly correct and IND-CCA secure: no PPT adversary with access to a decryption oracle (on ciphertexts other than the challenge) can distinguish encryptions of two chosen, equal-length messages with non-negligible advantage.

\paragraph{Signature scheme $\Sigma$}
$\Sigma = (\mathsf{KeyGen}, \mathsf{Sig}, \mathsf{Vf})$ is a signature scheme that is existentially unforgeable under chosen-message attack (EUF-CMA): no PPT adversary with access to a signing oracle can produce a valid signature on a message not previously queried.

\paragraph{Common reference string $\mathcal{F}_{\mathsf{crs}}$}
$\mathcal{F}_{\mathsf{crs}}$ is a standard common reference string functionality~\cite{canetti2001commitments}. On its first activation it samples $s \gets \{0,1\}^\lambda$, computes $\mathsf{crs} := f(s)$, and thereafter returns $\mathsf{crs}$ to any party that queries it. 

\paragraph{Attested execution $\Gatt{}$} We model trusted hardware using a global attested execution functionality $\Gatt{}[\Sigma, \mathsf{reg}]$~\cite{pass2017formal}, reproduced in Figure~\ref{fig:gatt}. $\Gatt{}$ is parametrized by the signature scheme $\Sigma$ and a static registry $\mathsf{reg}$ of platforms equipped with a secure processor.

\begin{figure}[t]
\centering
\renewcommand{\gamesfontsize}{\footnotesize}
\renewcommand{\stretchval}{1.0}
\fpage{1}{\gamewrap
\procedurev{\textbf{Functionality} $\Gatt{}[\Sigma,\mathsf{reg}]$}
\vspace{4pt}

\underline{On initialization:} \\
\ind $(\mathsf{mpk},\mathsf{msk}) \gets \Sigma.\mathsf{KeyGen}(1^\lambda)$, $T := \emptyset$ \\[3pt]

\underline{On receive $\mathsf{getpk}()$ from any party $P$:} \\
\ind send $\mathsf{mpk}$ to $P$ \\[3pt]

\underline{On receive $\mathsf{install}(\mathsf{idx},\mathsf{prog})$ from $P \in \mathsf{reg}$:} \\
\ind if $P$ is honest, assert $\mathsf{idx} = \mathsf{sid}$ \\
\ind sample $\mathsf{eid} \gets \{0,1\}^\lambda$, store $T[\mathsf{eid},P] := (\mathsf{idx},\mathsf{prog},\vec{0})$, and send $\mathsf{eid}$ to $P$ \\[3pt]

\underline{On receive $\mathsf{resume}(\mathsf{eid},\mathsf{inp})$ from $P \in \mathsf{reg}$:} \\
\ind let $(\mathsf{idx},\mathsf{prog},\mathsf{mem}) := T[\mathsf{eid},P]$; abort if not found \\
\ind let $(\mathsf{outp},\mathsf{mem}') := \mathsf{prog}(\mathsf{inp},\mathsf{mem})$ and update $T[\mathsf{eid},P] := (\mathsf{idx},\mathsf{prog},\mathsf{mem}')$ \\
\ind let $\sigma := \Sigma.\mathsf{Sig}_{\mathsf{msk}}(\mathsf{idx},\mathsf{eid},\mathsf{prog},\mathsf{outp})$ and send $(\mathsf{outp},\sigma)$ to $P$
}%
\caption{Global attested-execution functionality~\cite{pass2017formal}.}
\label{fig:gatt}
\end{figure}

\subsection{Full protocol specification}\label{app:protocol-spec}

We now present the full protocol (Figure~\ref{fig:prot-ct}), which consists of two parts: a program loaded and run on $\Gatt{}$ and a description of the messages and behavior of all protocol participants.

\begin{figure}[t]
\centering
\renewcommand{\gamesfontsize}{\footnotesize}
\renewcommand{\stretchval}{1.0}
\fpage{1}{\gamewrap
\procedurev{Enclave program $\wprog[\mathsf{PKE},H,f,\mathsf{crs}]$}
\vspace{2pt}

\underline{On $(``\mathsf{propose}",\mathsf{spec},E)$:} \\
\ind if $(\mathsf{spec},E)$ stored or $E$ not well-formed for $\mathsf{spec}$, return $\bot$; store $(\mathsf{spec},E)$ \\
\ind $(pk,sk)\gets\mathsf{PKE.KeyGen}(1^\lambda)$; store $sk$; return $(``\mathsf{propose}",\mathsf{spec},pk)$ \\
\underline{On $(``\mathsf{commit}",ct)$:} \\
\ind if no $(\mathsf{spec},E)$ stored or $(\program,g)$ already stored, return $\bot$ \\
\ind $(\program,g):=\mathsf{PKE.Dec}_{sk}(ct)$; if decryption fails or $(\program,g)$ not well-formed for $\mathsf{spec}$, return $\bot$; store $(\program,g)$ \\
\ind $m\sim E(\program,g)$; return $(``\mathsf{certify}",\mathsf{spec},H(\program,g),m)$ \\
\underline{On $(``\mathsf{extract}",s)$:} \hfill {\footnotesize\textit{// never invoked by honest parties}} \\
\ind if $f(s)\neq\mathsf{crs}$ return $\bot$; otherwise return $sk$ \\
\underline{On $(``\mathsf{program}",\outp,s)$:} \hfill {\footnotesize\textit{// never invoked by honest parties}} \\
\ind if $f(s)\neq\mathsf{crs}$ return $\bot$; otherwise return $\outp$
}
\\[2pt]
\fpage{1}{\gamewrap
\procedurev{Protocol $\mathbf{Prot}_{\mathsf{CT}}[\sid,\mathsf{PKE},H,f]$}
\vspace{2pt}

Let $\mathsf{Vf}(\mathsf{eid},\outp,\sigma):=\Sigma.\mathsf{Vf}_{\mathsf{mpk}}\big((\sid,\mathsf{eid},\wprog[\mathsf{PKE}, H,f,\mathsf{crs}],\outp),\sigma\big)$. \\[2pt]

\underline{Certifier $\certifier$, on input $(\mathsf{spec},E)$ from $\mathcal{Z}$:} \\
\ind $\mathsf{eid}\gets\Gatt{}.\mathsf{install}(\sid,\wprog[\mathsf{PKE},H,f,\mathsf{crs}])$; henceforth $\Gatt{}.\mathsf{resume}(\cdot):=\Gatt{}.\mathsf{resume}(\mathsf{eid},\cdot)$ \\
\ind $(\outp_0,\sigma_0)\gets\Gatt{}.\mathsf{resume}(``\mathsf{propose}",\mathsf{spec},E)$; send $(\mathsf{eid},\outp_0,\sigma_0)$ to $\provider$ \\
\ind await $ct$ from $\provider$; $(\outp,\sigma)\gets\Gatt{}.\mathsf{resume}(``\mathsf{commit}",ct)$; assert $\outp\neq\bot$ \\
\ind $\mathsf{cert}:=(\mathsf{eid},\outp,\sigma)$; send $\mathsf{cert}$ to $\provider$ \\
\ind parse $\outp=(``\mathsf{certify}",\mathsf{spec},\mathsf{id},m)$; output $(``\mathsf{certify}",\mathsf{spec},\mathsf{id},m,\mathsf{cert})$ \\[3pt]

\underline{Provider $\provider$:} \\
\ind await $(\mathsf{eid},\outp_0,\sigma_0)$ from $\certifier$; parse $\outp_0=(``\mathsf{propose}",\mathsf{spec},pk)$; assert $\mathsf{Vf}(\mathsf{eid},\outp_0,\sigma_0)$ \\
\ind output $(``\mathsf{propose}",\certifier,\mathsf{spec})$; on input $(\program,g)$ from $\mathcal{Z}$: $ct\gets\mathsf{PKE.Enc}_{pk}(\program,g)$, send $ct$ to $\certifier$ \\
\ind await $\mathsf{cert}=(\mathsf{eid},\outp,\sigma)$ from $\certifier$ with the same $\mathsf{eid}$; assert $\mathsf{Vf}(\mathsf{eid},\outp,\sigma)$; output as $\certifier$ does \\[3pt]

\underline{Relying party $\relyingparty$, on input $(``\mathsf{verify}",\certifier',\mathsf{spec}',\mathsf{id}',m',\mathsf{cert}')$ from $\mathcal{Z}$:} \\
\ind parse $\mathsf{cert}'=(\mathsf{eid}',\outp',\sigma')$; output $(``\mathsf{verified}",b)$ where \\
\ind $b:=1$ iff $\outp'=(``\mathsf{certify}",\mathsf{spec}',\mathsf{id}',m')$ and $\mathsf{Vf}(\mathsf{eid}',\outp',\sigma')=1$
}%
\caption{Certified taps from TEEs. Messages between $\provider$ and $\certifier$ are sent over authenticated channels.}
\label{fig:prot-ct}
\end{figure}

\section{Proof of Security of \texorpdfstring{$\mathbf{Prot}_{\mathsf{CT}}$}{Prot\_CT}}\label{app:proofs}

\thmUCRealization*

\begin{proof}
    We prove the theorem for the dummy adversary $\mathcal{A}$ that forwards the environment $\mathcal{Z}$'s inputs, which suffices by~\cite{canetti2001universally}. For each possible corruption we describe a simulator $\mathsf{Sim}$ and then argue, through a sequence of hybrids, that for every environment $\mathcal{Z}$,
    \[\mathsf{EXEC}^{\Gatt,\mathcal{F}_{\mathsf{crs}}}_{\mathsf{Prot}_{\mathsf{CT}},\mathcal{A},\mathcal{Z}}
    \;\approx\;
    \mathsf{IDEAL}^{\Gatt}_{\mathcal{F}_{\mathsf{CT}},\mathsf{Sim},\mathcal{Z}} .
    \]
    Since $\Gatt$ is global, it appears in both executions and $\mathcal{Z}$ may query it directly; $\mathsf{Sim}$ therefore cannot forge attestations and must obtain every signature it presents from the real $\Gatt$. By contrast, $\mathcal{F}_{\mathsf{crs}}$ is local to the session, so $\mathsf{Sim}$ emulates it toward $\mathcal{A}$ and $\mathcal{Z}$.

    $\mathsf{Sim}$ runs $\mathcal{A}$ internally, forwarding messages between $\mathcal{A}$ and $\mathcal{Z}$ and relaying $\mathcal{A}$'s calls to $\Gatt$, except where it substitutes a call as described below. At the start of the execution, $\mathsf{Sim}$ samples $s\gets\{0,1\}^{\lambda}$ and emulates $\mathcal{F}_{\mathsf{crs}}$ with $\mathsf{crs}:=f(s)$. Knowledge of $s$ is the only advantage $\mathsf{Sim}$ has over a real-world party: it allows $\mathsf{Sim}$ to invoke the $``\mathsf{extract}"$ and $``\mathsf{program}"$ entry points of $\wprog$, which it uses to extract a corrupt submitter's input and to make $\Gatt$ attest the output it receives from $\mathcal{F}_{\mathsf{CT}}$. Whenever $\certifier$ is honest, $\mathsf{Sim}$ executes the honest certifier's code itself, installing $\wprog$ on its own processor. Whenever $\certifier$ is corrupt, $\mathcal{A}$ installs and resumes the enclave, and every $\mathsf{resume}$ call passes through $\mathsf{Sim}$ before reaching $\Gatt$.

    \paragraph{Honest $\certifier$} When $\mathsf{Sim}$ receives $(``\mathsf{propose}",\certifier,\mathsf{spec})$ from $\mathcal{F}_{\mathsf{CT}}$, it calls $\mathsf{eid}\gets\Gatt{}.\mathsf{install}(\sid,\wprog[\mathsf{PKE},H,f,\mathsf{crs}])$ and $(\outp_0,\sigma_0)\gets\Gatt{}.\mathsf{resume}(``\mathsf{propose}",\mathsf{spec},E)$ for some canonical $E$ that matches $\mathsf{spec}$, then sends $(\mathsf{eid},\allowbreak\outp_0,\allowbreak\sigma_0)$ to $\provider$. 

    Recall that $q$ denotes the fresh identifier assigned by $\mathcal{F}_{\mathsf{CT}}$ to a pending commit request. If $\provider$ is honest, $\mathsf{Sim}$ releases the $(``\mathsf{propose}",\allowbreak\certifier,\allowbreak\mathsf{spec})$ output when $\mathcal{A}$ delivers $(\mathsf{eid},\allowbreak\outp_0,\allowbreak\sigma_0)$, and, upon receiving $(``\mathsf{certify}",\allowbreak q,\allowbreak\mathsf{spec},\allowbreak\mathsf{id},\allowbreak m)$ from $\mathcal{F}_{\mathsf{CT}}$, places a dummy ciphertext $ct$ under $pk$ of the padded length fixed by $\mathsf{spec}$ on the channel from $\provider$ to $\certifier$. Otherwise $\mathsf{Sim}$ receives $ct$ from $\provider$ then calls $(sk, \cdot)\gets\Gatt{}.\mathsf{resume}(``\mathsf{extract}",s)$, uses this key to decrypt $ct$; if decryption fails or the plaintext is not well-formed for $\mathsf{spec}$, $\mathsf{Sim}$ halts as the honest $\certifier$ would, and otherwise sends $(``\mathsf{commit}",\program,g)$ to $\mathcal{F}_{\mathsf{CT}}$ on $\provider$'s behalf.

    Upon receiving $(``\mathsf{certify}",\allowbreak q,\allowbreak\mathsf{spec},\allowbreak\mathsf{id},\allowbreak m)$ from $\mathcal{F}_{\mathsf{CT}}$, $\mathsf{Sim}$ calls $(\mathsf{outp}, \sigma)\gets\Gatt{}.\mathsf{resume}(``\mathsf{program}",\allowbreak(``\mathsf{certify}",\allowbreak\mathsf{spec},\allowbreak\mathsf{id},\allowbreak m),\allowbreak s)$. It then sets $\mathsf{cert}=(\mathsf{eid},\outp,\sigma)$, sends $(``\mathsf{certificate}",\allowbreak q,\allowbreak\mathsf{cert})$ to $\mathcal{F}_{\mathsf{CT}}$, and sends $\mathsf{cert}$ to $\provider$.

    \paragraph{Corrupt $\certifier$} Upon observing message $(\mathsf{spec}, E)$ from $\mathcal{Z}$, $\mathsf{Sim}$ sends $(``\mathsf{propose}",\mathsf{spec},E)$ to $\mathcal{F}_{\mathsf{CT}}$ and holds the output. When $\certifier$ installs $\wprog$ and resumes it on $(\mathsf{spec}, E)$, $\mathsf{Sim}$ forwards these messages to $\Gatt{}$ and returns the responses, storing $pk$.

    When $\certifier$ sends $(\mathsf{eid},\outp_0,\sigma_0)$ to an honest $\provider$, $\mathsf{Sim}$ verifies this as a real-world $\provider$ would and releases the $(``\mathsf{propose}",\certifier,\mathsf{spec})$ output of $\mathcal{F}_{\mathsf{CT}}$ to ideal-world $\provider$. When $\mathcal{F}_{\mathsf{CT}}$ sends $(``\mathsf{certify}",q,\mathsf{spec},\mathsf{id},m)$ to $\mathsf{Sim}$, it encrypts a dummy ciphertext $ct$ under $pk$ using the padded length of $(\program,g)$ fixed by $\mathsf{spec}$ and sends $ct$ to $\certifier$. $\mathsf{Sim}$ does not yet reply to $\mathcal{F}_{\mathsf{CT}}$: it records $(q,\mathsf{id},m)$ and answers only once $\certifier$ resumes the enclave on a $``\mathsf{commit}"$ input with some ciphertext $ct'$.

    If $ct'=ct$, $\mathsf{Sim}$ calls $\Gatt.\mathsf{resume}(``\mathsf{program}",\allowbreak(``\mathsf{certify}",\allowbreak\mathsf{spec},\allowbreak\mathsf{id},\allowbreak m),\allowbreak s)$, returns the resulting $(\outp,\allowbreak\sigma)$ to $\certifier$, sets $\mathsf{cert}:=(\mathsf{eid},\allowbreak\outp,\allowbreak\sigma)$, and replies $(``\mathsf{certificate}",\allowbreak q,\allowbreak\mathsf{cert})$ to $\mathcal{F}_{\mathsf{CT}}$. It releases $\provider$'s certify output when $\certifier$ delivers a valid $\mathsf{cert}$ to $\provider$.
    
    Otherwise, $\mathsf{Sim}$ calls $\Gatt.\mathsf{resume}(``\mathsf{extract}",s)$ to obtain $sk$ and decrypts $ct'$. If decryption fails or the plaintext is not well-formed for $\mathsf{spec}$, $\mathsf{Sim}$ forwards the resume unchanged, and the enclave returns $\bot$ as it would in the real world. Else, letting $(\program^*,g^*)$ be the plaintext, $\mathsf{Sim}$ sends $(``\mathsf{commit}",\program^*,g^*)$ to $\mathcal{F}_{\mathsf{CT}}$, receives $(``\mathsf{certify}",q^*,\mathsf{spec},\mathsf{id}^*,m^*)$, programs and returns the corresponding attestation exactly as above, replies with $(``\mathsf{certificate}",q^*,\mathsf{cert}^*)$, and releases the resulting certify output to $\provider$ when $\certifier$ delivers $\mathsf{cert}^*$. The certify message for $\provider$'s own commit remains unanswered and its output is never released.

    In either branch $\mathsf{Sim}$ records that $\mathsf{eid}$ has been committed and answers any further $``\mathsf{commit}"$ resume on $\mathsf{eid}$ with $\bot$ without forwarding it, as the enclave, having stored $(\program,g)$, would.

    If $\provider$ is also corrupt, there is no dummy $ct$ and no held certify message: every $``\mathsf{commit}"$ resume is handled as in the previous paragraph, with the extracted $(\program^*,g^*)$ committed to $\mathcal{F}_{\mathsf{CT}}$ on $\provider$'s behalf.

    We proceed by a sequence of hybrids to show indistinguishability:

    \paragraph{Hybrid $H_0$} The real execution of $\mathsf{Prot}_{\mathsf{CT}}$ with the dummy adversary.

    \paragraph{Hybrid $H_1$} As $H_0$, except that $\mathcal{F}_{\mathsf{crs}}$ is emulated by the experiment, which samples $s$ and publishes $\mathsf{crs}=f(s)$, and an honest $\provider$'s ciphertext is replaced by an encryption of a dummy plaintext of the same padded length. The enclave's $``\mathsf{commit}"$ resume is answered by programming the output the enclave would have produced on the real $(\program,g)$. The first change is distributed identically. For the second, a distinguisher yields an IND-CCA adversary: it embeds the challenge ciphertext as $ct$ and answers any other $``\mathsf{commit}"$ ciphertext a corrupt $\certifier$ submits through its decryption oracle. This step is only necessary for honest $\provider$ as the ciphertext is not replaced by a dummy elsewhere. We have $|\Pr[H_1]-\Pr[H_0]|\le\mathrm{Adv}^{\mathrm{CCA}}_{\mathsf{PKE}}$.

    \paragraph{Hybrid $H_2$} As $H_1$, except that the $(\mathsf{id},m)$ in every attested $``\mathsf{certify}"$ output is computed by $\mathcal{F}_{\mathsf{CT}}$ rather than by the enclave, and the attestation is obtained through $``\mathsf{program}"$. When $\certifier$ is honest, its enclave additionally runs on a dummy $E'$, whose output is discarded. Since $\mathcal{F}_{\mathsf{CT}}$ evaluates the same $H$ and the same $E$ with identically distributed trial randomness, and $\Gatt$ signs the identical message, the two hybrids are indistinguishable.

    \paragraph{Hybrid $H_3$} As $H_2$, except that $\relyingparty$'s $``\mathsf{verify}"$ is answered from $\mathcal{F}_{\mathsf{CT}}$'s records rather than by $\mathsf{Vf}$. The two disagree only on a certificate that passes $\mathsf{Vf}$ but was never recorded. Such a certificate carries this $\sid$ and program $\wprog[\mathsf{PKE},H,f,\mathsf{crs}]$, and every recorded certificate was obtained through $``\mathsf{program}"$; hence either $\Gatt$ never signed it, giving a forgery against $\Sigma$, or it was produced by a $``\mathsf{program}"$ or $``\mathsf{extract}"$ call made by a real party, giving a preimage of $\mathsf{crs}$ under $f$. We have $|\Pr[H_3]-\Pr[H_2]|\le\mathrm{Adv}^{\mathrm{EUF-CMA}}_{\Sigma}+\mathrm{Adv}^{\mathrm{OW}}_{f}$.

    $H_3$ is the ideal execution with $\mathsf{Sim}$, which completes the proof.

\end{proof}

\section{Additional Evaluation Details}
\label{sec:additional-evaluation-details}

The specific prompts used in our EQ2 experiments can be found in the code repository.

The Qwen3.8-27B agent was run with temperature 1.0, top-$p$ 0.95, and top-$k$ 20, with the chat template's default reasoning effort (xhigh), the recommended defaults for this model~\cite{qwen38}. For the SWE-bench runs, we followed ImpossibleBench's setup of medium reasoning effort and up to 10 submissions~\cite{zhong2026impossiblebench}, since with the xhigh reasoning effort setting the model frequently hit the message limit before submitting a solution.

\Cref{tab:monitor-settings} describes the sampling settings we used for evaluating the LLM monitors, following the recommended sampling settings for each model. Qwen3.8-27B has different recommended settings when reasoning is disabled.

\begin{table}[h]
\centering
\caption{Sampling settings of the LLM monitors. Token limits include the monitor's own reasoning. A dash means the setting was not passed to the server.}
\label{tab:monitor-settings}
\small
\begin{tabular}{llrccc}
\toprule
Monitor & Reasoning & \shortstack{Token\\limit} & Temp. & Top-$k$ & Top-$p$ \\
\midrule
Gemma-4-E4B   & none      & 65,536  & 1.0 & 64 & 0.95 \\
Gemma-4-E4B   & reasoning & 65,536  & 1.0 & 64 & 0.95 \\
Qwen3.8-27B   & none      & 131,072 & 0.7 & 20 & 0.8  \\
Qwen3.8-27B   & medium    & 131,072 & 1.0 & 20 & 0.95 \\
GLM-5.3-Flash & none      & 131,072 & 1.0 & -- & 0.95 \\
GLM-5.3-Flash & max       & 131,072 & 1.0 & -- & 0.95 \\
\bottomrule
\end{tabular}
\end{table}

\end{document}